\documentclass[11pt,a4paper]{article}
\pdfoutput=1
\usepackage{amssymb,amsmath,enumerate,mathrsfs,amsfonts}
\usepackage{graphicx,rotate,multicol}
\usepackage{multirow}
\usepackage{jheppub}
\usepackage{blkarray}
\usepackage{multirow}
\usepackage{pdflscape}%change page orientation
\usepackage{dcolumn}% Align table columns on decimal point
\usepackage{bm}% bold math
\usepackage{dcolumn}% Align table columns on decimal point
\usepackage{textcomp}% Align table columns on decimal point
\usepackage{float}
\usepackage{subfig}
\usepackage{hypcap}
\usepackage[]{hyperref}
\usepackage{adjustbox}
\usepackage{makecell}
\usepackage{color}
\usepackage{pifont}
\usepackage{appendix}
\usepackage{url}
\usepackage{cancel}
\allowdisplaybreaks[1]
\usepackage{import}
\usepackage{subfiles}
\usepackage{filecontents}
\usepackage{slashed}
\usepackage{lineno}
\usepackage{placeins}
\usepackage{booktabs}
\usepackage{soul}
\usepackage{changes}

\let\Oldsection\section
\renewcommand{\section}{\FloatBarrier\Oldsection}

\let\Oldsubsection\subsection
\renewcommand{\subsection}{\FloatBarrier\Oldsubsection}

\let\Oldsubsubsection\subsubsection
\renewcommand{\subsubsection}{\FloatBarrier\Oldsubsubsection}
\hypersetup{
  unicode=false,          % non-Latin characters in Acrobat?s bookmarks
  pdftoolbar=true,        % show Acrobat?s toolbar?
 pdfmenubar=true,        % show Acrobat?s menu?
 pdffitwindow=true,     % window fit to page when opened
 pdfstartview={FitH},    % fits the width of the page to the window
 pdfsubject={GUT and Topological defects},   % subject of the document
 pdfnewwindow=true,      % links in new window
 pdfcreator={RevTeX},
 colorlinks=true,       % false: boxed links; true: colored links
 linkcolor=red,          % color of internal links
 citecolor=blue,        % color of links to bibliography
 filecolor=black,      % color of file links
 urlcolor=blue,           % color of external links
  }
\usepackage{latexsym}
\usepackage{color}
\usepackage{bm}
\usepackage{prettyref}
\usepackage{comment}
\usepackage{numprint}
\usepackage[squaren]{SIunits}
\usepackage{array,booktabs,tabularx,fancybox}

\usepackage{slashed}

\usepackage{rotating}

\usepackage{float}

\usepackage{color}
\usepackage{multirow}
\long\def\rpl#1!!#2!!{\textcolor{red}{#1} \textcolor{blue}{#2}}
\long\def\commagda#1!!{\textcolor{green}{#1}}

\newcolumntype{Z}{>{\centering\arraybackslash}X}
\def \order(#1){{\cal O} \left(#1 \right)}

\makeatletter
\renewcommand*\env@matrix[1][*\c@MaxMatrixCols c]{%
	\hskip -\arraycolsep
	\let\@ifnextchar\new@ifnextchar
	\array{#1}}
\makeatother

\allowdisplaybreaks

\newtheorem{theorem}{Theorem}[section]

\newtheorem{cor}{Corollary}

\newcommand{\N}[1]{\widetilde \nu}

\title{
Bounds on the mixing of additional neutrino and quark states from matrix theory
}
\author[a]{Wojciech Flieger,}
\author[b]{Janusz Gluza,}  
\author[b]{Biswajit Karmakar,}
\author[b]{Jonathan Ronca}

\affiliation[a]{Faculty of Physics, Astronomy and Applied Computer Science, Jagiellonian University, \\
ul. \L{}ojasiewicza 11, 30-348 Krak\'{o}w, Poland}
\affiliation[b]{Institute of Physics, University of Silesia, Katowice, Poland}

\emailAdd{wojciech.flieger@uj.edu.pl}
\emailAdd{janusz.gluza@us.edu.pl}
\emailAdd{biswajit.karmakar@us.edu.pl}
\emailAdd{jonathan.ronca@us.edu.pl}

\abstract{
Using a dilation procedure and cosine-sine decomposition, we reconstruct the full unitary mixing matrix from the sub-matrices of known quarks and neutrinos. To facilitate this step, we invoke the Sing–Thompson and Weyl–Horn theorems.
We derive constraints on individual mixing elements between known (standard) and new (exotic) states in both sectors, alongside an analysis of their correlations.
Unlike the strong correlations observed in the neutrino sector, correlations among the standard-exotic mixing elements in the quark sector remain mild.
For quarks, we obtain $1\sigma$ upper bounds of $0.025$, $0.026$, and $0.013$ on the magnitudes of individual $u$, $c$, and $t$ mixings with an exotic state.  For neutrinos, we establish new individual limits on the $\vert U_{e N} \vert, \vert U_{\mu N} \vert$, and  $\vert U_{\tau N} \vert$ mixings for scenarios involving one or two additional neutrino states with intermediate masses $m \geq 10~\text{eV}$. While prior bounds on the sum of these squared elements can be tighter under specific assumptions, our approach establishes more general bounds without relying on those approximations.
A substantial region of the allowed parameter space involving additional neutrino mixing can also be probed by the current and future generations of non-oscillation experiments such as single beta decay and neutrinoless double beta decay programs. For a $10~\text{eV}$ exotic neutrino in the $3+1$ scenario, KATRIN, LEGEND-200, and KamLAND-Zen~800 already exclude the upper $\vert{}U_{e4}\vert{}$ boundary, and cosmological bounds close the $0\nu\beta\beta$ cancellation funnels. Upcoming $\beta$-decay (KATRIN, Project~8) and $0\nu\beta\beta$ (nEXO) experiments will further probe a large fraction of the non-unitary parameter space across both mass orderings.}

\begin{document}

\maketitle

\section{Introduction} 
The existence of additional neutrino flavors remains a central open question in neutrino physics. 
That there are three (electron, muon, and tau) types of neutrino  flavors is a well-established fact, and nowadays textbook knowledge \cite{Giunti:2007ry}.
Early accelerator measurements, such as the analysis of 106 Z-decay events measured by the MARK II detector at SLC lacked the precision to definitively determine how many neutrino species exist. The effective number of neutrino flavors defined as  $ N_\nu \equiv {\left( \frac{\Gamma_{inv}}{\Gamma_{lept}} \right)}^{\rm meas} \bigg/\, {\left( \frac{\Gamma_{\nu\bar{\nu}}}{\Gamma_{lept}} \right)}^{\rm SM}$ \cite{ALEPH:2005ab} was determined to be $N_\nu = 3.8 \pm 1.4$ \cite{PhysRevLett.63.724}. In this equation $`\rm{meas}$' and $`\rm{SM}$' stands for `measurement' and `Standard Model', respectively. Yet the same year (1989), four LEP collaborations narrowed the $N_\nu$ number to $N_\nu = 3.12 \pm 0.19$.
After several years of data collection ($\sim$17 million of Z-decays in total), the final result for $N_\nu$ established by LEP and SLD collaborations was $N_{\nu}=2.9840 \pm 0.0082$. 
It is worth mentioning that the recent reevaluation of the data \cite{Voutsinas:2019hwu,Janot:2019oyi}, including higher order QED corrections to Bhabha scattering, constrain further the value of $N_\nu$, which is now $N_\nu= 2.9963 \pm 0.0074$.  The new $N_\nu$ value is much closer to 3 but below that number. 
There are also in-depth cosmological analyses related to the problem of the effective number of neutrino flavors. The updated cosmological $N_{\rm eff}$ value is 3.040 \cite{Froustey:2020mcq}, a similar value can be found in ~\cite{deSalas:2016ztq},  
see also \cite{Bennett:2019ewm,diValentino:2022njd}. 

The slight deficit in $N_\nu$ measured in $Z$-boson decays may signal that the standard neutrinos couple to the $Z$ boson more weakly than predicted within the SM, suppressing the partial decay width $\Gamma_{\nu\bar{\nu}}$. Such a reduced $Z\nu\bar{\nu}$ coupling naturally arises if standard neutrinos mix with additional exotic states; indeed, extending the SM with right-handed neutrinos predicts $N_\nu < 3$ \cite{Jarlskog:1990kt}. Moreover, non-zero standard-exotic mixing induces non-unitarity in the $3 \times 3$ submatrix describing the three known neutrino flavors, generalizing the standard unitary Pontecorvo–Maki–Nakagawa–Sakata (PMNS) matrix \cite{Pontecorvo:1957qd,Maki:1962mu}.
This matrix is parametrized by Euler angles $\theta_{12}$, $\theta_{13}$, $\theta_{23}$ ($c_{13}\equiv \cos \theta_{13}$, etc.) and complex phase $\delta$ (Dirac neutrinos)
\begin{small}
\begin{eqnarray}
\label{pmns_para}
U_{\texttt{PMNS}}&=&
\left(
\begin{array}{ccc}
1 & 0 & 0 \\
0 & c_{23}  & s_{23} \\
0 & -s_{23} & c_{23}
\end{array}
\right)
\left(
\begin{array}{ccc}
c_{13} & 0 & s_{13} e^{-i\delta} \\
0 & 1 & 0 \\
-s_{13} e^{i\delta} & 0 & c_{13}
\end{array}
\right)
\left(
\begin{array}{ccc}
c_{12} & s_{12} & 0 \\
-s_{12} & c_{12} & 0 \\
0 & 0 & 1
\end{array}
\right) \equiv 
\left(
\begin{array}{ccc}
U_{e1} & U_{e2} & U_{e3} \\
U_{\mu 1} & U_{\mu 2} & U_{\mu 3} \\
U_{\tau 1} & U_{\tau 2} & U_{\tau 3}
\end{array}
\right).
\end{eqnarray}
\end{small} 
Current experimental data still permit non-unitary effects within the PMNS framework. From the perspective of precision neutrino studies linking $Z$-boson decay physics and neutrino oscillations, scenarios involving exotic neutrinos represent compelling avenues for physics beyond the Standard Model. Although intriguing anomalies have been reported in certain experiments, a definitive claim for additional neutrino flavors remains premature; for instance, a critical reanalysis of the Neutrino-4 data disfavors the $3+1$ neutrino oscillation hypothesis at the electronvolt mass scale \cite{Giunti:2021iti}. Looking ahead, future colliders—most notably the FCC-ee, which will collect unprecedented statistics at the $Z$-boson resonance—will probe tiny standard–exotic neutrino mixings across mass scales both below and above the $Z$-boson mass \cite{FCC:2025lpp}.

While neutrino flavor mixing is structurally analogous to quark mixing, both employing a $3\times3$ transformation matrix between weak and mass eigenstates (for Dirac fields), the two matrices differ substantially in their phenomenology and theoretical implications.
In the quark sector, mixing described by the Cabibbo--Kobayashi--Maskawa (CKM) matrix $V_{\texttt{CKM}}$ \cite{Cabibbo:1963yz,Kobayashi:1973fv} is nearly a diagonal identity matrix ($\theta_{12} \approx 13^\circ$, $\theta_{23} \approx 2.4^\circ$, $\theta_{13} \approx 0.2^\circ$), whereas the PMNS matrix exhibits large to near-maximal mixing angles  ($\theta_{12} \approx 33^\circ$, $\theta_{23} \approx 45^\circ$, $\theta_{13} \approx 8.5^\circ$). The quark sector features a strong hierarchy ($m_u \ll m_c \ll m_t$), while the leptonic sector shows compressed splittings with an absolute scale under $0.1\,\text{eV}$. 

There is an extensive literature on extended $3+1$ CKM mixing schemes; see, e.g., \cite{Marciano:1985pd,Marciano:2007zz,Lacker:2010zz,Alok:2010zj,Ricciardi:2013cda,Sharma:2019tef,Kaur:2024jlo}. Additional quark states can induce new processes, such as exotic muon decays \cite{Babu:2002ica}, as well as mixing with new heavy quarks, e.g., $V_{uD}$ \cite{Langacker:1988ur}. Other beyond-the-Standard-Model scenarios discussed in the literature  include quantum loop effects from a $Z_\chi$ boson, supersymmetry, leptoquarks, and compositeness   \cite{ParticleDataGroup:2026mpi}. Among these extensions, the most tightly constrained is the sequential fourth-generation scenario, in which the additional quarks retain standard SM gauge and Yukawa couplings.
TeV is a typical scale with excluded potentially new states which mix with known quarks. 
To give an example, in case of vector-like quarks (VLQ), both left- and right-handed components of vector-like quarks transform identically under the electroweak gauge group $SU(2)_L$. Their masses are generated by explicit gauge-invariant Dirac mass terms rather than relying on the Higgs vacuum expectation value. Consequently, heavy VLQs decouple in loop processes and do not multiply the $gg \to H$ Higgs production amplitude \cite{Aguilar-Saavedra:2013qpa}.
Current direct LHC searches for pair-produced vector-like top/bottom partners constrain their masses to $m_Q \gtrsim 1.3\text{--}1.5\,\text{TeV}$ depending on branchings into $Wb, Zt,$ and $Ht$ \cite{CMS:2019eqb}. 

Let us note that the anomaly cancellation in the SM leads to the conclusion that the number of lepton and quark generations should be the same. Adding exotic neutrinos does not require adding any additional quark generations (the exotic neutrino contributes zero to all gauge anomaly calculations). 

In this work we will use the matrix theory approach developed in \cite{Bielas:2017lok,Flieger:2019eor} to update constraints on neutrino and quark number of families. These methods are very general and model agnostic allowing to study neutrinos and quarks under the same formalism.
It has been discovered that the proper quantities to study deviations from unitarity of the mixing matrices as well as full unitary mixing matrix are singular values. Deviation from unity any of singular values indicates non-unitarity. However, physically meaningful are only matrices with singular values less or equal to one, the so called contraction. This is due to the fact that only contractions can be extended to a larger unitary matrix, via the procedure known as dilation, describing the complete mixing theory. Moreover, the minimal dimension of such extension is not arbitrary but is encoded in the number of singular values strictly less than one. By this property we can study in detail scenarios with a different number of additional neutrinos or quarks.
A crucial step in this analysis is to obtain $3 \times 3$ mixing matrices such that the number of singular values smaller than one precisely matches the number of additional states.
This is achieved with help of the inverse singular value problem which tells us how to construct matrices with a prescribe set of singular values.
The unitary dilation of any contraction can be obtained through the so-called cosine-sine (CS) decomposition. In that way we have access to the standard-exotic block of the full unitary matrix which in what follows will be denoted by `$se$'.
The primary goal of this work is to derive updated bounds on the mixing of the known neutrinos and quarks with these potential new states. For neutrinos, we perform this analysis in the CP-conserving regime for scenarios with one and two additional exotic states, whereas for quarks we focus on the case of a single additional state. Combining these algebraic tools with current experimental data, we establish new constraints on standard–exotic mixing in both sectors.

The paper is organized as follows. Section~\ref{sec:SC} introduces singular values, the cosine–sine decomposition, and the unitary dilation procedure for $3+1$ and $3+2$ matrices. Section~\ref{sec:svp} addresses the inverse singular value problem, applying the Sing–Thompson and Weyl–Horn theorems to construct mixing matrices with a prescribed spectrum of singular values. Section~\ref{sec:dataLH} details our methodology for bounding standard–exotic mixing from experimental data via the CS decomposition. In Sec.~\ref{sec:neutrino}, we analyze the neutrino sector with one and two additional states and illustrate the resulting implications for tritium beta decay and neutrinoless double beta decay within the $3+1$ scenario. Section~\ref{sec:quark} extends this analysis to the quark sector with one additional state, and we conclude with a summary and outlook.

\section{Singular values and CS decomposition \label{sec:SC}}

Let us consider a complex $m \times n$ matrix $\tilde{U} \in \mathbb{C}^{m \times n}$. The singular values of the matrix $\tilde{U}$ are defined as follows
\begin{align}
\sigma_{i}(\tilde{U}) = \sqrt{\lambda_{i}(\tilde{U}^{\dag}\tilde{U})} \quad i = 1,\hdots , \min(m,n) \,,
\end{align}
where $\lambda_i(\tilde{U})$ denotes the $i$-th eigenvalue of a matrix $\tilde{U}$, and $\tilde{U}^{\dag}=(\tilde{U}^{T})^{*}$ is the Hermitian conjugate. We will denote the set of singular values of a given matrix $\tilde{U}$ by $\sigma(\tilde{U})$.
Let $U \in \mathbb{C}^{m \times m}$ be a unitary matrix, i.e., $U^{\dag}U = UU^{\dag}= I$, where $I$ is the $m \times m$ identity matrix.
For unitary matrices, all singular values are equal to one; thus, for any given matrix, any deviation from unity of any of its singular values is an indicator for non-unitarity. Of particular interest are matrices whose singular values are smaller or equal to one. They form a class of so-called {\it contractions}. Importantly, any contraction $\tilde{U}$ and only contractions can be extended to a higher dimensional unitary matrix through the procedure known as dilation 
\begin{align}
\tilde{U} \xrightarrow{\text{dilation}}
\left(
\begin{array}{cc}
\tilde{U} & U_{se} \\
U_{es} & U_{ee}
\end{array}
\right) \equiv U \rightarrow UU^{\dag}=I.   
\end{align}
As we can see, the initial contraction $\tilde{U}$ ends up being the top diagonal block of a higher dimensional matrix $U$, which is an important feature of this procedure.
Moreover, the minimal possible unitary extension is not arbitrary, but it is encoded in the number of singular values strictly less than one.
As an example, let us look at a physically motivated $m=3$ case. Let $\tilde{U} \in \mathbb{C}^{3 \times 3}$ be a contraction; we have four possibilities
\begin{align}
&\text{unitary scenario: } \sigma_{1}(\tilde{U}) = \sigma_{2}(\tilde{U}) = \sigma_{3}(\tilde{U}) =1  \,, \label{eq:unitary} \\
&3+1 \text{ scenario: } \sigma_{1}(\tilde{U}) = \sigma_{2}(\tilde{U}) = 1 ,\sigma_{3}(\tilde{U}) < 1 \,, \label{eq:31} \\
&3+2 \text{ scenario: } \sigma_{1}(\tilde{U}) = 1, \sigma_{2}(\tilde{U}) < 1 ,\sigma_{3}(\tilde{U}) < 1 \,, \\
&3+3 \text{ scenario: } \sigma_{1}(\tilde{U}) < 1, \sigma_{2}(\tilde{U}) < 1 ,\sigma_{3}(\tilde{U}) < 1 \label{eq:3_3} \,. 
\end{align}

The unitary scenario is trivial: extension to higher dimensional matrix means that there are no additional mixings beyond the original $\tilde{U}$. For the $3+1$ scenario, $\tilde{U}$ is no longer unitary and its minimal unitary extension is $4 \times 4$. However, since this resulting $4 \times 4$ matrix is unitary, it can be further trivially extended to higher-dimensional unitary matrices, i.e., fifth and next states are decoupled from the mixing with the first four states. For the matrices corresponding to the $3+2$ scenario the minimal unitary extension is $5 \times 5$. Similarly, for the $3+3$ scenario the minimal possible unitary extension is $6 \times 6$. 
The classification in Eqs.  \eqref{eq:unitary}-\eqref{eq:3_3} is crucial as it imposes additional constraints on the experimental data. Instead of the full parameter space, we can focus only on subsets of matrices, each corresponding to a different minimal extension. This can be clearly seen from the geometric perspective, since mixing matrices form a convex region spanned by unitary matrices \cite{Bielas:2017lok, Flieger:2022ekj} where each of these subsets corresponds to one of the faces. {\it As a result of exploring these subsets individually, we may expect tighter bounds for the elements of the full unitary matrix. }
 
The unitary dilation of any contraction can be obtained through the so-called cosine-sine decomposition.
\begin{theorem}
\label{CS_decomposition}
Let the unitary matrix $U \in \mathbb{C}^{(n+m) \times (n+m)}$ be partitioned as
\begin{align}
U=
\begin{blockarray}{ccc}
n & m & \\ 
\begin{block}{(cc)c}
\tilde{U} & U_{se} & \ n \\
U_{es} & U_{ee} & \ m \\
\end{block}
\end{blockarray},
\end{align}
If $m \geq n$, then there are unitary matrices $W_{1}, Q_{1} \in \mathbb{C}^{n \times n}$ and unitary matrices $W_{2}, Q_{2} \in \mathbb{C}^{m \times m}$ such that
\begin{align}
\begin{split}
&\left(
\begin{array}{cc}
\tilde{U} & U_{se} \\
U_{es} & U_{ee}
\end{array}
\right)= 
\left(
\begin{array}{cc}
W_{1} & 0 \\
0 & W_{2}
\end{array}
\right)
\left(
\begin{array}{c|cc}
C & -S & 0 \\ \hline
S & C & 0 \\
0 & 0 & I_{m-n}
\end{array}
\right)
\left(
\begin{array}{cc}
Q_{1}^{\dag} & 0 \\
0 & Q_{2}^{\dag}
\end{array}
\right),
\end{split}
\end{align}
where $C \geq 0$ and $S \geq 0$ are diagonal matrices satisfying $C^{2} + S^{2}=I_{n}$.
\end{theorem}
To construct the smallest possible unitary dilation we will use the following variant of the CS decomposition.
\begin{cor}
\label{min_dim}
The parametrization of the unitary dilation of the smallest size is given by
\begin{align}
\begin{split}
&
\left(
\begin{array}{cc}
\tilde{U} & U_{se} \\
U_{es} & U_{ee}\
\end{array}
\right)=
\left(
\begin{array}{cc}
W_{1} & 0 \\
0 & W_{2} 
\end{array}
\right)
\left(
\begin{array}{cc|c}
I_{r} & 0 & 0 \\
0 & C & -S \\ \hline
0 & S & C
\end{array}
\right)
\left(
\begin{array}{cc}
Q_{1}^{\dag} & 0 \\
0 & Q_{2}^{\dag}
\end{array}
\right),
\end{split}
\end{align}
where $r=n-m$ is the number of singular values equal to 1 and $C={\rm diag}(c_{1},...,c_{m})$ with $\vert c_{i} \vert <1$ for $i=1,...,m$.
\end{cor}

In this work, we consider the minimal extensions of $3 \times 3$ matrices corresponding to the $3+1$ and $3+2$ scenarios. In particular, we are interested in the estimation of the top-right $U_{se}$ block. Due to the structure of the CS decomposition, the elements of the $U_{se}$ can be obtained explicitly.

In the $3+1$ scenario, the CS decomposition gives
\begin{align}\label{eq:cs_3_1}
\left(
\begin{array}{cc}
\tilde{U} & U_{se} \\
U_{es} & U_{ee}\
\end{array}
\right)=\left(
\begin{array}{cc}
W_{1} & 0 \\
0 & W_{2} 
\end{array}
\right)
\left(
\begin{array}{ccc|c}
1 & 0 & 0 & 0\\
0 & 1 & 0 & 0 \\ 
0 & 0 & c & -s \\ \hline
0 & 0 & s & c
\end{array}
\right)
\left(
\begin{array}{cc}
Q_{1}^{\dag} & 0 \\
0 & Q_{2}^{\dag}
\end{array}
\right).
\end{align}
Here
\begin{align}
\tilde{U} = W_{1} \hat{C} Q_{1}^{\dag}
\end{align}
is a singular value decomposition of the $\tilde{U}$ mixing matrix.
The $U_{se}$ is given by
\begin{align}\label{eq:lh_3_1}
U_{se}=W_{1}\hat{S}Q_{2}^{\dag},    
\end{align}
where $W_{1} \in \mathbb{C}^{3 \times 3}$ is unitary, $\hat{S}=(0,0,-s)^{T}$ and $Q_{2} = e^{i \theta}, \theta \in (0, 2 \pi]$. The structure of the $\hat{S}$ matrix implies that only the third column of the $W_{1}$ matrix is important in our estimation
\begin{align}
U_{se} = -(w_{e3},w_{\mu 3},w_{\tau 3})^{T}se^{-i\theta}.    
\end{align}

Similarly, the CS decomposition for the $3+2$ scenario is given by
\begin{align}\label{eq:cs_3_2}
\left(
\begin{array}{cc}
\tilde{U} & U_{se} \\
U_{es} & U_{ee}\
\end{array}
\right)=\left(
\begin{array}{cc}
W_{1} & 0 \\
0 & W_{2} 
\end{array}
\right)
\left(
\begin{array}{ccc|cc}
1 & 0 & 0 & 0 & 0\\
0 & c_{1} & 0 & -s_{1} & 0 \\ 
0 & 0 & c_{2} & 0 & -s_{2} \\ \hline
0 & s_{1} & 0 & c_{1} & 0 \\
0 & 0 & s_{2} & 0 & c_{2}
\end{array}
\right)
\left(
\begin{array}{cc}
Q_{1}^{\dag} & 0 \\
0 & Q_{2}^{\dag}
\end{array}
\right).
\end{align}
which gives

\begin{align}
U_{se}=-
\left(
\begin{array}{cc}
w_{12}s_{1}c - w_{13}s_{2}s & w_{12}s_{1}s + w_{13}s_{2}c \\
w_{22}s_{1}c - w_{23}s_{2}s & w_{22}s_{1}s + w_{23}s_{2}c \\
w_{32}s_{1}c - w_{33}s_{2}s & w_{32}s_{1}s + w_{33}s_{2}c
\end{array}
\right)
\end{align}

The $U_{se}$ matrix can be written as a product
\begin{align}
U_{se} = W_{1} \hat{S} Q_{2}^{\dag} \,,
\label{eq:light_heavy_matrix}
\end{align}
where
\begin{align}\label{eq:3_2_s_matrix}
\hat{S}= 
\begin{pmatrix}
0 & 0 \\
-s_{1} & 0 \\
0 & -s_{2}
\end{pmatrix} \,.
\end{align}
and $Q_{2}$ is a $2 \times 2$ unitary matrix.

\section{Inverse singular value problem} \label{sec:svp}
 
While standard analyses compute the singular values of a given matrix, our focus on specific subsets of $3 \times 3$ contractions requires us to consider the inverse problem: given a target set $\lbrace \sigma_{1}, \sigma_{2}, \sigma_{3} \rbrace$, we look for a $3 \times 3$ matrix $\tilde{U}$ satisfying $\sigma(\tilde{U}) = \lbrace \sigma_{1}, \sigma_{2}, \sigma_{3} \rbrace$.

This approach provides direct control over the matrices arising in the $3+1$ and $3+2$ scenarios. Although this reconstruction is inherently non-unique---as infinitely many matrices can share a given spectrum of singular values---this degeneracy is advantageous: it allows us to sample matrices with identical singular values whose elements span the full allowed parameter space. Constructing $\tilde{U}$ is nonetheless non-trivial, and it requires inverse singular value techniques, which restrict the structural form of the resulting matrices.

The connection between diagonal elements and singular values is given by the following theorem:
\begin{theorem}[Sing-Thompson] 
Let $\sigma_1 \geq \cdots \geq \sigma_n \geq 0$ and let $d_1,\ldots,d_n \in \mathbb{C}$, with 
\begin{align} 
|d_1| \geq \cdots \geq |d_n|. 
\end{align} 
There exists $A \in \mathbb{C}^{n \times n}$ such that 
\begin{gather}
\operatorname{diag}(A)=(d_1,\ldots,d_n), \\
\sigma(A)=\lbrace \sigma_1, \, \ldots , \sigma_n \rbrace \,,
\end{gather}
if and only if 
\begin{align}
\sum_{j=1}^{k}|d_j| \leq \sum_{j=1}^{k}\sigma_j \qquad (k=1,\ldots,n) 
\end{align}
and 
\begin{align}
\sum_{j=1}^{n-1}|d_j|-|d_n| \leq \sum_{j=1}^{n-1}\sigma_j-\sigma_n. 
\end{align}
\end{theorem}

This theorem will be used to construct general $3 \times 3$ complex matrices with prescribed singular values that do not have any additional structure or decomposition (we will apply it to quarks). 
For neutrinos, where we have access to the lower triangular matrix describing deviation from unitarity, the construction can be simplified. This is due to the fact that for triangular matrices diagonal elements correspond to eigenvalues; thus we can use the following theorem connecting singular values and eigenvalues.
\begin{theorem}[Weyl-Horn]
Given any $n \times n$ matrix $A$, let its eigenvalues $\lambda_{i}$ and singular values $\sigma_{i}$ be ordered decreasingly
\begin{align}
\vert \lambda_{1} \vert \geq \cdots \geq \vert \lambda_{n} \vert \,, \text{ and } \sigma_{1} \geq \cdots \geq \sigma_{n}\,.
\end{align}
Then
\begin{align}
&\prod_{i=1}^{k} \vert \lambda_{i} \vert \leq \prod_{i=1}^{k} \sigma_{i} \text{ for } k=1,\cdots n-1 \,, \\
&\prod_{i=1}^{n} \vert \lambda_{i} \vert = \prod_{i=1}^{n} \sigma_{i} \,.
\end{align}
\end{theorem}
In both cases, the exact implementation of the construction will be based on the algorithm of Ref. \cite{Wu_2014}. One must remember that we work with numerical matrices and we need to establish the accuracy for which we claim that two singular values are different from each other. A detailed analysis of this problem was discussed in \cite{Flieger:2019eor}, and accordingly, we set such accuracy to $3\times 10^{-5}$.

\section{From data to additional mixing \label{sec:dataLH}}
 
In this Section, we combine the formalism and the concepts from the previous two Sections in order to obtain bounds for the standard-exotic mixing.
As a starting point, we construct a non-unitary mixing matrix $\tilde U$. This matrix must fulfill two requirements: 
\begin{itemize}
\item[1.] all its elements must lie within the current bounds for the $3 \times 3$ mixing elements;
\item[2.] their singular values $\sigma(\tilde U)$ must satisfy Eqs.~\eqref{eq:31}-\eqref{eq:3_3} so that we can study scenarios with different number of additional states. 
\end{itemize}

Such matrices can be constructed via the Sing–Thompson theorem for quarks or the Weyl–Horn theorem for neutrinos. These theorems take as input the target singular values $\sigma(\tilde{U})$, together with either the diagonal entries or the eigenvalues.\footnote{For neutrinos, we consider lower-triangular matrices, whose diagonal entries coincide with their eigenvalues.} Because not every reconstructed matrix satisfies all phenomenological constraints, we generate $1{,}000$ realizations for each set of singular values and discard those that fall outside the current experimental bounds. Notably, once the singular values and diagonal entries are fixed, these theorems tightly constrain the remaining matrix elements.

Once the matrices $\tilde{U}$ are constructed, we extract the standard-exotic mixing via the CS decomposition, applying Cor.~\ref{min_dim}. First, we compute the singular value decomposition of $\tilde{U}$:
\begin{align}
\tilde{U} = W_{1} \hat{C} Q_{1}^{\dag} \,. 
\end{align}
where $\hat C = {\rm diag} (I , C)$. Finally, via Eq.~\eqref{eq:lh_3_1}, we find the standard-exotic mixing block:
\begin{align}
U_{se} = W_{1} \hat{S} Q_{2}^{\dag} \,,
\end{align}
where $\hat S = (0, S)^T$, $S$ satisfies $S^2 = I - C^2$ and $Q_{2}$ is a free unitary matrix.

As an example, let us consider a $3+1$ neutrino mixing matrix, with one additional neutrino. In this case, according to Eq.~\eqref{eq:31}, along with elements being within the current bounds, $\tilde{U}$ has the following set of singular values
\begin{align}\label{eq:ex_sing_val}
\sigma(\tilde{U}) = \lbrace  1, 1, \sigma_{3} \rbrace \,,
\end{align}
where $\sigma_{3} <1$. For diagonal entries, we select values within the allowed experimental bounds that satisfy the inequalities imposed by the respective theorem, yielding a $3 \times 3$ matrix with the singular values of Eq.~\eqref{eq:ex_sing_val}.
From the CS decomposition, it follows that $\hat{S} = (0, 0, -\sqrt{1-\sigma_{3}^{2}})^{T}$, and
$Q_{2} = e^{i \theta}$ with $\theta \in (0, 2\pi]$, i.e., it is a one-dimensional phase. In this manner, the standard-exotic mixing can be fully reconstructed from the $3 \times 3$ submatrix $\tilde{U}$.

To justify the choice of $1{,}000$ matrices constructed for each set of singular values let us look at the following example for the $3+1$ scenario in the neutrino sector. We consider the following set of singular values of $\tilde{U}$
\begin{align}
\sigma(\tilde{U}) = \lbrace 1\pm 3\times 10^{-5}, 1\pm 3\times 10^{-5}, \sigma_{3}  \rbrace \,.
\end{align}
We will consider the first two singular values with the step $3\times 10^{-5}$ so each of them takes three values. For the $\sigma_{3}$ we will start from the value $0.94862$ and increase it by $0.01$ such that we have $\sigma_{1} \geq \sigma_{2} \geq \sigma_{3}$. In total, we consider $36$ distinct set of singular values. For each of these sets we constructed $10^{2}$, $10^{3}$, $10^{4}$ and $10^{5}$ matrices and evaluate the the upper bound for the $\vert U_{se} \vert$
\begin{align}
\vert U_{e 4} \vert &= \lbrace 0.08727, 0.08723, 0.08739, 0.08741 \rbrace \,, \\
\vert U_{\mu 4} \vert &= \lbrace 0.09383, 0.09521, 0.09515, 0.09532 \rbrace \,, \\
\vert U_{\tau 4} \vert &= \lbrace 0.20396, 0.2050, 0.20539, 0.20563 \rbrace \,, 
\end{align}
where first element in each set corresponds to $10^{2}$, second to $10^{3}$, third $10^{4}$ and the last one to $10^{5}$ constructed matrices. We can see that $10^{2}$ gives the weakest estimation. Even if we can observe a differences between $10^{3}$, $10^{4}$ and $10^{5}$, we need to keep in mind that all available bounds for the standard-exotic mixing are provided with two digits precision. This shows that with that precision $10^{3}$ constructed matrices provide saturation to establish the bounds for $\vert U_{se} \vert$.

\section{Precise bounds for the standard-exotic neutrino mixing}\label{sec:neutrino}

For neutrinos, mixing between flavor and mass eigenstates is encoded in the $3 \times 3$ PMNS matrix $U_{\texttt{PMNS}}$ introduced in Eq. \eqref{pmns_para}, with current bounds on its mixing parameters given in \cite{Esteban:2024eli}. In a complete theory, this mixing matrix must be unitary in order to conserve the total probability during neutrino oscillations. However, current experimental data do not rule out the existence of more than three neutrino states. Consequently, $U_{\texttt{PMNS}}$ may not be unitary on its own, instead forming a $3 \times 3$ submatrix of a larger unitary matrix that includes additional exotic states.

One common way to parametrize deviations from unitarity in the neutrino sector is through the $\alpha$ parametrization \cite{Escrihuela:2015wra, Xing:2007zj},
\begin{align}\label{eq:alpha_para}
U_{\texttt{PMNS}} = (I-\alpha) U_{1} \equiv T U_{1} \,,
\end{align}
where $\alpha$ is a $3 \times 3$ lower-triangular matrix encoding deviations from unitarity and $U_{1}$ is a unitary matrix. Alternatively, non-unitarity can be described via the $\eta$ parametrization \cite{Broncano:2002rw, Fernandez-Martinez:2007iaa},
\begin{align}
U_{\texttt{PMNS}} = (I-\eta) U_{2} \,,
\end{align}
where $\eta$ is a Hermitian matrix quantifying small deviations from unitarity and $U_{2}$ is a unitary matrix (see \cite{Naredo-Tuero:2024zrg} for up-to-date bounds on $\eta$). At leading order, these two parametrizations are related by \cite{Blennow:2016jkn}
\begin{align}
\alpha_{ij} = \eta_{ij} + \mathcal{O}(\eta^{2}) \quad (i = j) \,, \qquad \alpha_{ij} = 2\eta_{ij} + \mathcal{O}(\eta^{2}) \quad (i \neq j) \,. \label{eq:alphaeta}
\end{align}

In this work, we adopt the $\alpha$ parametrization. Because the unitary factor $U_{1}$ does not affect the singular values of $U_{\texttt{PMNS}}$, the lower-triangular matrix $T = I - \alpha$ forms the basis of our analysis. Current limits at $1.645\sigma$ (90\% CL) on the elements of $\alpha$ are taken from \cite{Blennow:2025qgd}, specifically those derived from averaged neutrino oscillations probing exotic neutrinos with masses\footnote{This corresponds to scenario~II in \cite{Flieger:2019eor}. For heavy exotic neutrinos with masses $m > M_{Z}$, significantly stronger bounds arise from flavor and electroweak precision observables, including measurements of $M_W$, $|V_{ud}|$, and the invisible $Z$ decay width $\Gamma_{\mathrm{inv}}$ \cite{Blennow:2025qgd, Naredo-Tuero:2024zrg}.} $m \geq 10$\;eV. These limits translate into the following entrywise bounds on $T$ \cite{Blennow:2025qgd}
\begin{align} \label{eq:t_matrix}
T \in
\begin{pmatrix}
\left[ 0.9916 , 1 \right] & 0 & 0 \\
\vert 0.018 \vert & \left[ 0.988 , 1 \right] & 0 \\
\vert 0.061 \vert & \vert 0.0091 \vert & \left[ 0.971, 1 \right] 
\end{pmatrix} \,.
\end{align}
Focusing on the CP-conserving case, all entries of $T$ are taken to be real. From the bounds in \eqref{eq:t_matrix}, we can determine the minimal and maximal allowed singular values

\begin{align}\label{eq:neutrino_sv_lower_bound}
\begin{split}
&\sigma_{1} \in [0.99163, 1.0327], \\
&\sigma_{2} \in [0.98086, 1.00423], \\
&\sigma_{3} \in [0.94862, 1].
\end{split}
\end{align}
From the lower bound we can see that there is still a lot of space for the non-unitarity of the neutrino mixing matrix in all three different scenarios. We can also see that upper bounds go beyond unity for the first and second singular values. Since we know that these do not correspond to physical matrices, we will consider the upper bounds of all three singular values to be equal to 1 (up to the $3\times 10^{-5}$ error estimate discussed earlier).

\subsection{3+1 scenario}\label{sec:3p1}
In the $3+1$ scenario, the first two singular values are equal to one and only the third singular value varies. However, since we need to take into account the uncertainty of numerical determination of the singular values, we will consider the first and second singular values lying in the range $[0.99997, 1.00003]$ and for the $\sigma_{3}$ we start with $0.94862$ established in Eq. \eqref{eq:neutrino_sv_lower_bound} and increase it by $5\times 10^{-4}$. This provides $618$ distinguished set of singular values.
One can imagine that since the lower bounds in Eq. \eqref{eq:neutrino_sv_lower_bound} were obtained without considering a specific scenario in Eqs. \eqref{eq:unitary}-\eqref{eq:3_3} they do not necessarily need to be the lower bound for the $3+1$ scenario. 
Indeed, we found that from $618$ sets of singular values we were able to construct matrices for $355$ sets. This allows us to establish the lower bound for $\sigma_{3}$ in the $3+1$ scenario to be
\begin{align}
\min (\sigma_{3}) = 0.97012 \,.
\end{align}
Using the CS decomposition, we are able to establish bounds for the standard-exotic mixing 
\begin{align}\label{eq:ulhmax31}
\vert U_{se} \vert_{1.645 \sigma} \in 
\begin{pmatrix} 
\left[ 0.00002,\,0.095 \right] \\ 
\left[ 0.00033,\,0.095 \right] \\ 
\left[ 0.0145,\,0.24 \right] 
\end{pmatrix}
\,, \quad
\vert U_{se} \vert_{2 \sigma} \leq 
\begin{pmatrix} 
0.104  \\ 
0.105  \\ 
0.26 
\end{pmatrix}. 
\end{align}

We observe that the lower bounds are non-zero for all three elements, confirming the findings in \cite{Flieger:2019eor}, and the upper bounds for $\vert U_{\mu 4} \vert$ and $\vert U_{\tau 4} \vert$ are stronger than in \cite{Flieger:2019eor}. 
 
The minimal and maximal elements of $\vert U_{se} \vert$ in Eq. (\ref{eq:ulhmax31}) are chosen from all CS decomposed matrices we found after dilation procedure for initial $3 \times 3$ matrices. 
Below, we present the actual physical standard-exotic mixing matrices, for which one of their entries corresponds to its minimal or maximal value in Eq. (\ref{eq:ulhmax31}).
For ease of reading, we highlight the corresponding elements in bold.

\begin{align}
\mbox{min } U_{e4} &\quad \begin{pmatrix}{\bf 0.00002} \\ -0.00788 \\ 0.02641 \end{pmatrix},
&\mbox{max } U_{e4} &\quad \begin{pmatrix}{\bf-0.09466} \\ -0.09422  \\ 0.09351 \end{pmatrix}, \label{eq:31ue4}
 & & \\[1em]
\mbox{min } U_{\mu 4} &\quad  \begin{pmatrix} -0.00995 \\ {\bf 0.00033} \\ 0.02570 \end{pmatrix},
&\mbox{max } U_{\mu 4} &\quad  \begin{pmatrix} -0.02331 \\ {\bf 0.09541} \\ 0.09500 \end{pmatrix},   \label{eq:31umu4}
 & & \\[1em]
\mbox{min } U_{\tau 4} &\quad  \begin{pmatrix} 0.01647 \\ -0.01669 \\ {\bf -0.01449} \end{pmatrix}, 
&\mbox{max } U_{\tau 4} &\quad  \begin{pmatrix} 0.01359 \\ 0.02512 \\ {\bf -0.23892} \end{pmatrix}.   \label{eq:31utau4} 
\end{align}

It has been argued that, for the small mixing angles approximation, the standard-exotic mixing can be related to the $\alpha$ parameters as \cite{Blennow:2025qgd}
\begin{align}\label{eq:lh_alpha_approx}
\alpha_{i i} \simeq \frac{1}{2} \vert U_{i 4} \vert^{2} \,.
\end{align}
Taking into account the current bounds for the $\alpha$ parameters  
and using the approximation given above,
the following bounds have been obtained \cite{Blennow:2025qgd}
\begin{equation}\label{eq:lh_alpha}
|U_{e 4}|^2 \leq 0.0042 \,, \qquad
|U_{\mu 4}|^2 \leq 0.006 \,, \qquad
|U_{\tau 4}|^2 \leq 0.0145 \,.
\end{equation}

Using our present approach, from Eq. \eqref{eq:ulhmax31} we get

\begin{equation}
|U_{e 4}|^2 \leq 0.009 \,, \qquad
|U_{\mu 4}|^2 \leq 0.0091 \,, \qquad
|U_{\tau 4}|^2 \leq 0.057 \,.
\end{equation}

These bounds are less restrictive than those obtained using approximate relations between the standard–exotic mixings and the $\alpha$ parameters. However, the limits on standard–exotic mixing in Eq. \eqref{eq:lh_alpha}, which rely on the approximations in Eq. \eqref{eq:lh_alpha_approx}, are overly tight. Our analysis shows that wider parameter ranges remain allowed while still satisfying the same experimental oscillation constraints. Here we give an explicit example, which fully demonstrates the steps we are taking for the CS decomposition in the construction of the full unitary matrix.  
Let us consider the following $T$ matrix within the current bounds  Eq. 
\eqref{eq:t_matrix}

\begin{align}
T = \left(
\begin{array}{ccc}
 0.995522 & 0 & 0 \\
 0.00893847 & 0.99552 & 0 \\
 -0.00889992 & 0.0089416 & 0.995519 \\
\end{array}
\right) \,,
\end{align}
 for which singular values are:
\begin{align}
\sigma(T) = \lbrace 1, 1, 0.98662  \rbrace \,.
\end{align}
 
First,  following Eq. (\ref{eq:alpha_para}), we multiply the $T$ matrix by a $3 \times 3$ unitary matrix $U_{1}$, parametrized in terms of Euler angles with $\theta_{12} = 33.8027^{\circ}$, $\theta_{23} = 47.9048^{\circ}$, $\theta_{13} = 8.30346^{\circ}$, and $\delta = 0$. These benchmark values lie well within the current experimental bounds for a normal-ordering PMNS matrix \cite{Esteban:2024eli}
 
\begin{align}
U_{1}=\left(
\begin{array}{ccc}
 0.822247 & 0.550503 & 0.144416 \\
 -0.461994 & 0.497427 & 0.734253 \\
 0.332372 & -0.670457 & 0.663337 \\
\end{array}
\right) \,.
\end{align}
The resulting $3 \times 3$ mixing matrix is
\begin{align}
\tilde{U} = TU_{1} = 
\left(
\begin{array}{ccc}
 0.818565 & 0.548038 & 0.143769 \\
 -0.452574 & 0.500119 & 0.732255 \\
 0.319434 & -0.667904 & 0.665644 \\
\end{array}
\right) \,.
\end{align}

The singular values of $\tilde{U}$ coincide with those of $T$, and $\tilde{U}$ lies within the current bounds for three-neutrino flavor mixing \cite{Esteban:2024eli}. We now construct the full $4 \times 4$ unitary mixing matrix via the CS decomposition. In Eq.  \eqref{eq:cs_3_1}, the matrices $W_{1}$ and $Q_{1}$ are obtained from the singular value decomposition of $\tilde{U}$, while the one-dimensional parameters $W_{2}$ and $Q_{2}$ are simply set to $1$. Applying this decomposition yields the $4 \times 4$ unitary mixing matrix

\begin{align}
U=
\left(
\begin{array}{cccc}
 0.818565 & 0.548038 & 0.143769 & 0.0945349 \\
 -0.452574 & 0.500119 & 0.732255 & -0.0941294 \\
 0.319434 & -0.667904 & 0.665644 & 0.0937219 \\
 -0.151955 & 0.0586492 & -0.00714562 & 0.98662 \\
\end{array}
\right) \,.
\end{align}
As expected, $\tilde{U}$ occupies the upper-left $3 \times 3$ block of $U$, and one can directly verify that $U$ is indeed unitary. For our analysis, the quantity of interest is the standard--exotic mixing, given by the first three entries of the last column
\begin{align}
U_{se} = \begin{pmatrix} 0.0945349 \\ -0.0941294 \\ 0.0937219 \end{pmatrix}\,.
\end{align}
We can see that the standard-exotic mixing lies within the obtained ranges in Eq.  \eqref{eq:31ue4} and their squares are
\begin{align}
\vert U_{e4} \vert^{2} = 0.0089 \,, \\
\vert U_{\mu 4} \vert^{2} = 0.0089 \,, \\
\vert U_{\tau 4} \vert^{2} = 0.0088 \,. 
\end{align}
Notably, the resulting mixing values for the electron and muon flavors exceed the estimates in Eq. \eqref{eq:lh_alpha}, indicating that those bounds are overly restrictive.

\begin{figure}[h!]
    \centering
    \includegraphics[width=.32\linewidth]{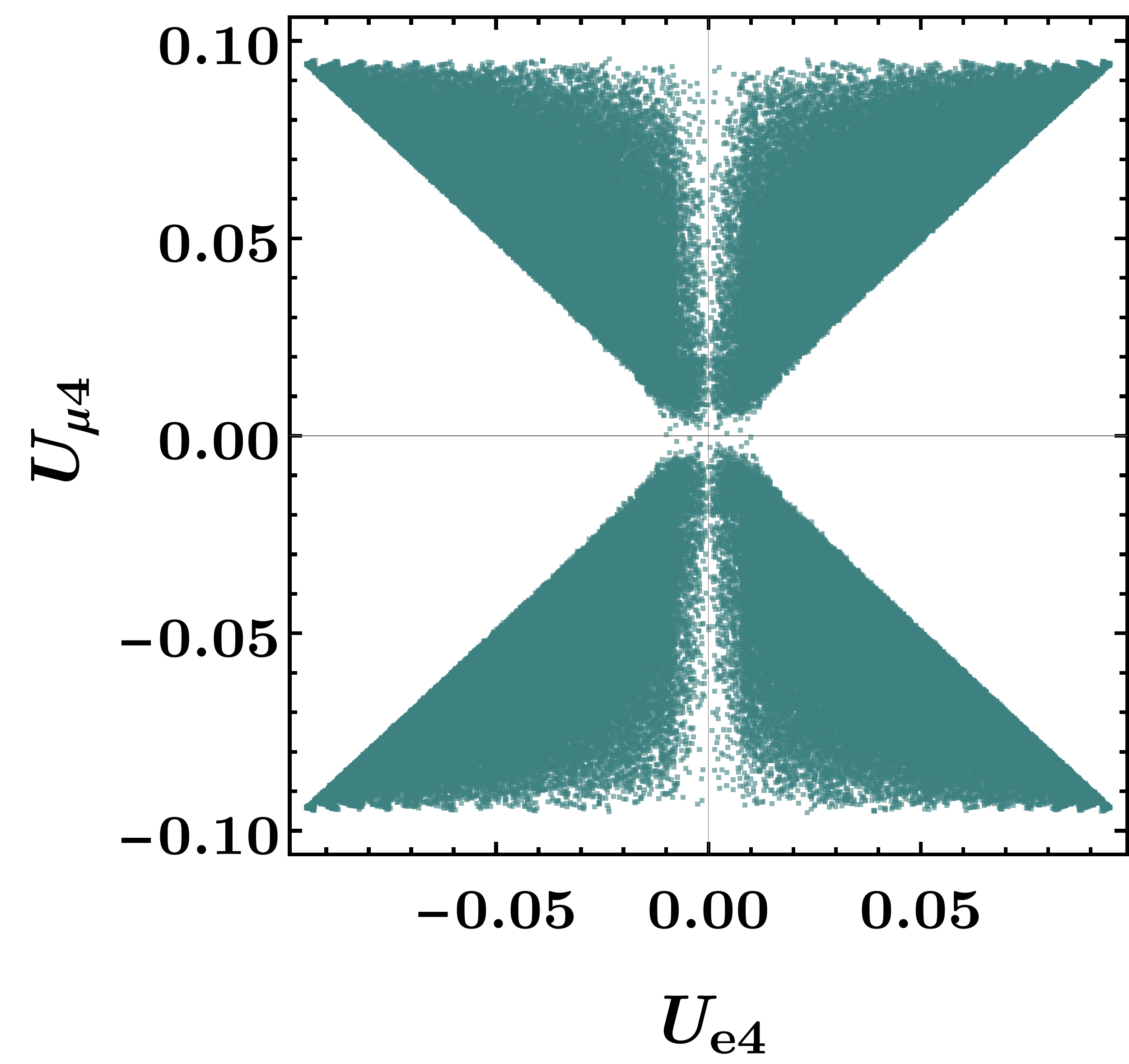}
    \includegraphics[width=.32\linewidth]{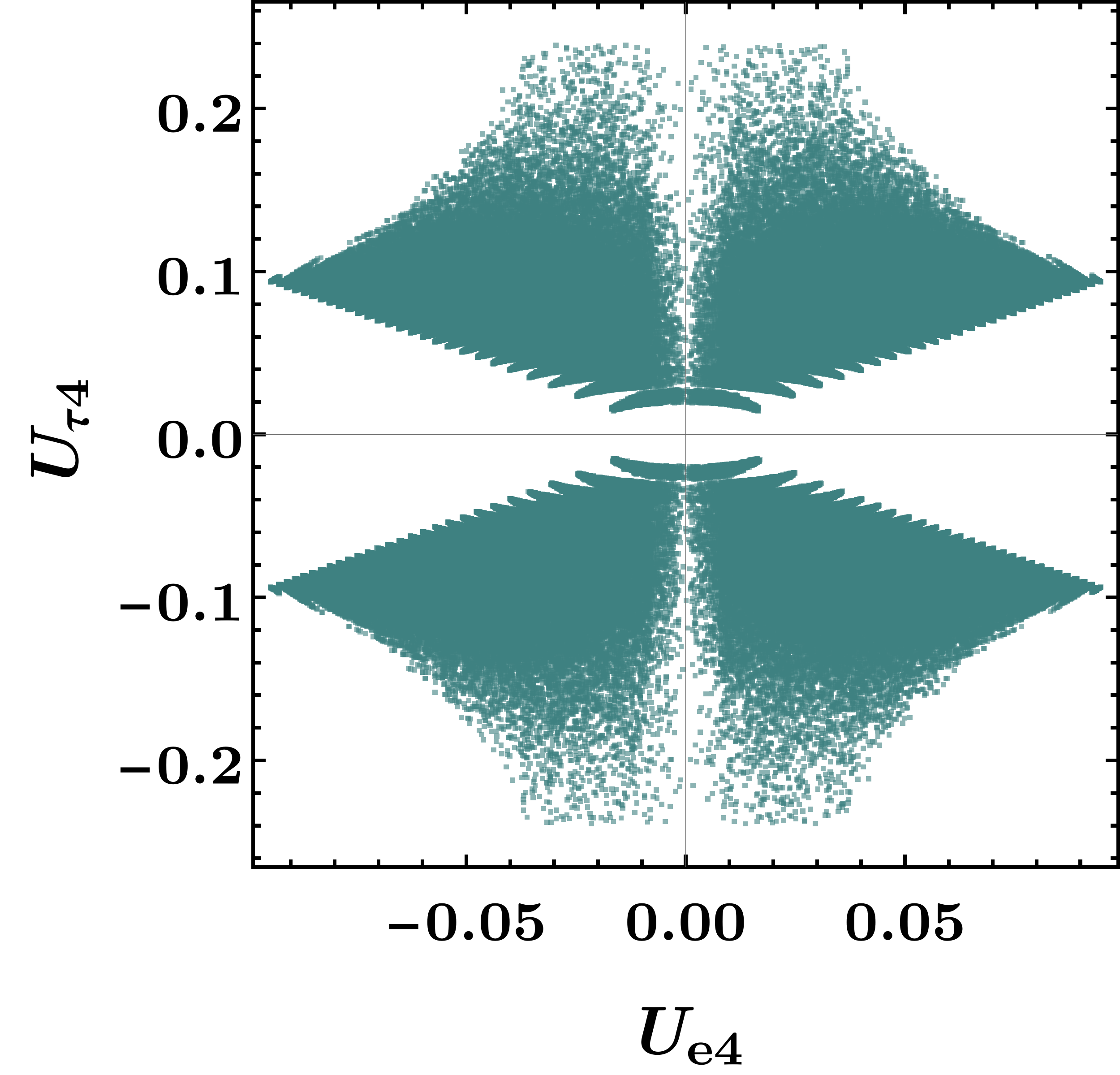}
    \includegraphics[width=.32\linewidth]{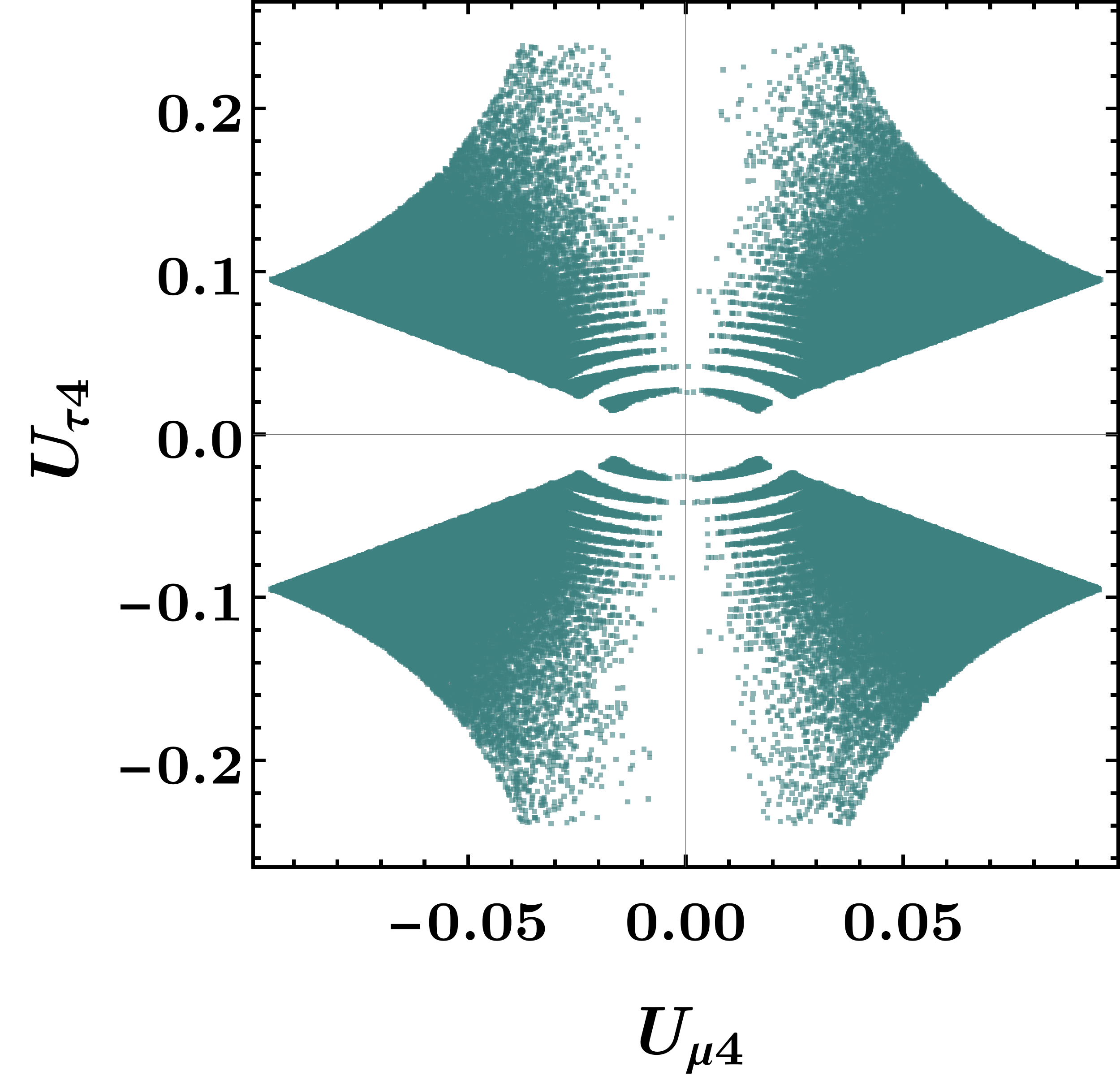}
    \caption{Correlations among the elements of $U_{\alpha 4}$ in the 3+1 scenario. }
    \label{fig:3p1}
\end{figure}

In Fig.~\ref{fig:3p1}, we present the correlations observed among the allowed standard-exotic mixings in the 3+1 scenario. The main constraint for these elements emerges from the unitarity of the full $4 \times 4$ mixing matrix. However, due to the structure of the CS decomposition, these values are strongly dictated by the singular value decomposition of the $3 \times 3$ mixing matrix; this is rooted in the $T$ matrices constructed via the Sing–Thompson and Weyl–Horn theorems (Section~\ref{sec:svp}).
To our knowledge, such correlations between standard and exotic mixing elements have not been identified previously; a detailed mathematical exploration of this feature lies beyond the scope of the present work.
 
\subsection{3+2 scenario}
A similar analysis can be done for the $3+2$ scenario. In this case the first singular value again takes three values is in the range $[0.99997, 1.00003]$, $\sigma_{2}$ starts at $0.98086$ and $\sigma_{3}$ at $0.94862$ established in Eq. \eqref{eq:neutrino_sv_lower_bound}, and we increase them by $5\times 10^{-4}$. In that way we obtain $9828$ distinguished set of singular values. Similarly to the $3+1$ scenario since the bounds in Eq. \eqref{eq:neutrino_sv_lower_bound} were established without restricting to any specific scenario, we found that for $5637$ among the $9828$ singular values sets we were able to construct matrices lying within the current experimental limits in Eq. \eqref{eq:t_matrix}.
From this we established the minimal values for the singular values in the $3+2$ scenario to be
\begin{align}
\min (\sigma_{2}) = 0.98086 \,, \\
\min (\sigma_{3}) = 0.96212 \,.
\end{align}
Using the CS decomposition, we can establish bound for the maximal standard-exotic mixing elements
\begin{align}
\vert U_{se} \vert \leq 
\left(
\begin{array}{cc}
 0.13 & 0.13 \\
 0.15 & 0.15 \\
 0.24 & 0.24 \\
\end{array}
\right) \,.
\label{eq:ulhmax32}
\end{align}

The minimal absolute values for the mixing matrix elements are zero in the $3+2$. Note that the matrix $\vert U_{se} \vert$ in Eq.~(\ref{eq:ulhmax32}) shows global bounds for all elements; its entries do not appear simultaneously within any physical mixing matrix. Below, we present the actual matrices, each corresponding to a single maximal element from $\vert U_{se} \vert$
\begin{align}
  \mbox{max } U_{e4} &\quad
\begin{pmatrix}
 {\bf 0.12946} & 0.00102 \\
-0.13598 & 0.03714 \\
 0.02735 & 0.19224 
\end{pmatrix},
&
  \mbox{max } U_{e5} &\quad
\begin{pmatrix}
-0.00019 & {\bf 0.12947} \\
-0.07624 & 0.10433 \\
-0.07373 & -0.10824 
\end{pmatrix},
\\[1em]
  \mbox{max } U_{\mu 4} &\quad 
 \begin{pmatrix}
 0.00169 & -0.05802 \\
{\bf -0.15445} &  0.00116 \\
 0.02799 &  0.19349 
\end{pmatrix},
&
  \mbox{max } U_{\mu 5} &\quad
\begin{pmatrix}
 0.03679 & -0.00849 \\
 0.00031 &  {\bf 0.15444} \\
 0.19851 &  0.02759 
\end{pmatrix},
\\[1em]
  \mbox{max } U_{\tau 4} &\quad
\begin{pmatrix}
-0.03211 & -0.11198 \\
-0.02012 & -0.14438 \\
{\bf -0.23869} & -0.00669 
\end{pmatrix},
&
  \mbox{max } U_{\tau 5} &\quad
\begin{pmatrix}
-0.11828 & -0.01234 \\
-0.13614 & -0.01069 \\
 0.00293 &  {\bf 0.23899} 
\end{pmatrix}. 
\end{align}

Let us provide also the bounds for the sum of squares for each row. Even if the above matrices each correspond to one of the elements being maximal, this does not automatically guarantee that the sum of squares will also be maximal. After checking the maximal sum of squares for each row we get the following bounds
\begin{equation}
\sum_{i=4}^{5} |U_{e i}|^2 \leq 0.017 \,, \qquad
\sum_{i=4}^{5} |U_{\mu i}|^2 \leq 0.024 \,, \qquad
\sum_{i=4}^{5} |U_{\tau i}|^2 \leq 0.057 \,.
\end{equation}
We can see that in the $3+2$ scenario these bounds are much larger than the ones in the scenario with just one additional neutrino. This might seem counterintuitive at first since one would expect that the total bound for additional neutrinos should be comparable regardless of the number of additional neutrinos. However, one needs to remember that the main constraint for the structure of the full matrix is its unitarity. If the standard-exotic mixing is larger in the $3+2$ scenario, then the elements of the $3 \times 3$ mixing matrix have to be smaller to compensate for the difference. Thus, scenarios with one and two additional neutrinos differ also in the structure of the mixing matrix corresponding to standard neutrinos. 

\begin{figure}
    \centering
    \includegraphics[width=1\linewidth]{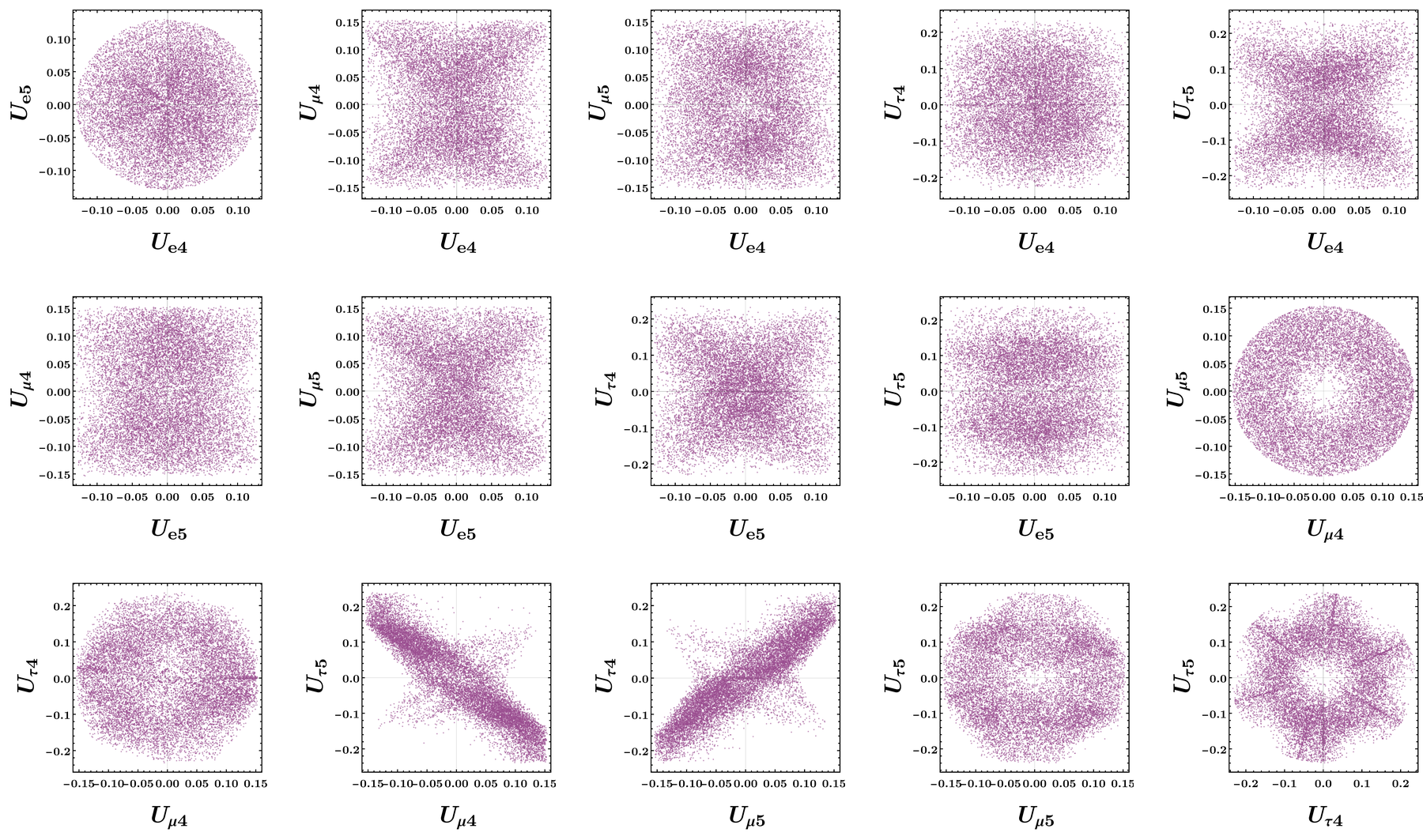}
    \caption{Correlations among the elements of $U_{se}$ in the $3+2$ scenario.}
    \label{fig:3p2}
\end{figure}

Fig.~\ref{fig:3p2} shows the correlations between elements of the standard-exotic block of the full $5 \times 5$ mixing matrix. Again, the main constraint for these elements comes from the unitarity requirement of the full matrix. Since there are more elements than in the $3+1$ scenario, the correlation patterns are even more intriguing. Understanding such patterns can be crucial for future model building in theories with additional neutrinos.

\subsection{Effective electron neutrino mass}

In this section, using the $3+1$ framework, we show how our theoretically derived standard-exotic mixing bounds translate into testable predictions across complementary observables at current and next-generation neutrino experiments.

The kinematics of single beta decay, such as the tritium endpoint measurements conducted by the KATRIN experiment, provide a probe of the absolute neutrino mass scale. The observable in these processes is the effective electron neutrino mass, $m_\beta$, which is dictated by the incoherent sum of the neutrino mass eigenstates:
\begin{equation}
    m_\beta = \sqrt{\sum_{i} |U_{ei}|^2 m_i^2} \ .
\end{equation}
Within the $3+1$ neutrino framework, the introduction of an eV-scale exotic state modifies the total observable mass. By factoring out the exotic contribution and utilizing the unitarity of the extended mixing matrix, the effective mass can be expressed as
\begin{equation}
    m_\beta = \sqrt{(1 - |U_{e4}|^2) m_\nu^2 + |U_{e4}|^2 m_4^2} \ ,
\end{equation}
where $m_\nu^2 \equiv \sum_{i=1}^3 |U_{ei}|^2 m_i^2 / (1 - |U_{e4}|^2)$ denotes  three-generation standard neutrino contribution, and $m_4$ is the mass of the exotic neutrino. This exotic neutrino is identified as the additional neutrino in the 3+1 scenario.

 \begin{figure}[h!]
    \centering
    \includegraphics[width=.45\linewidth]{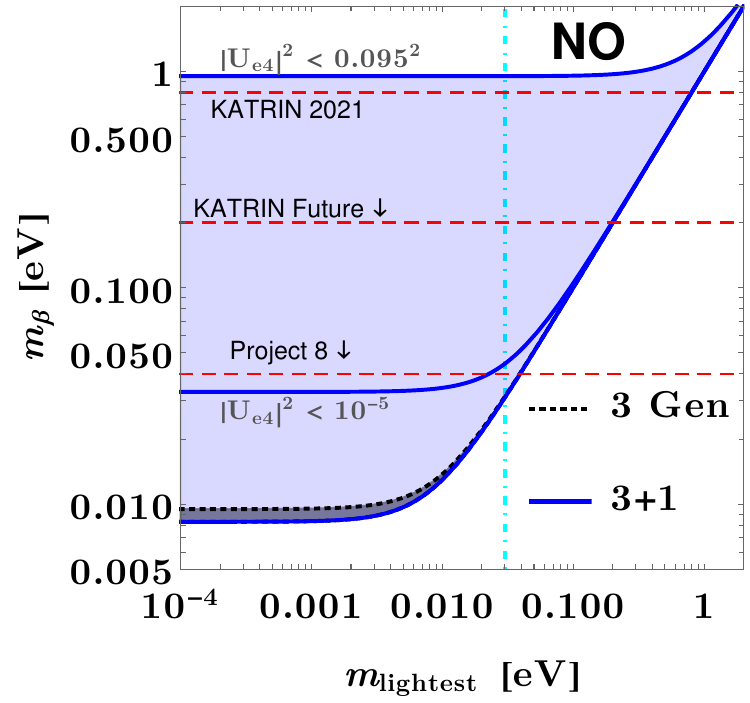}\qquad
    \includegraphics[width=.45\linewidth]{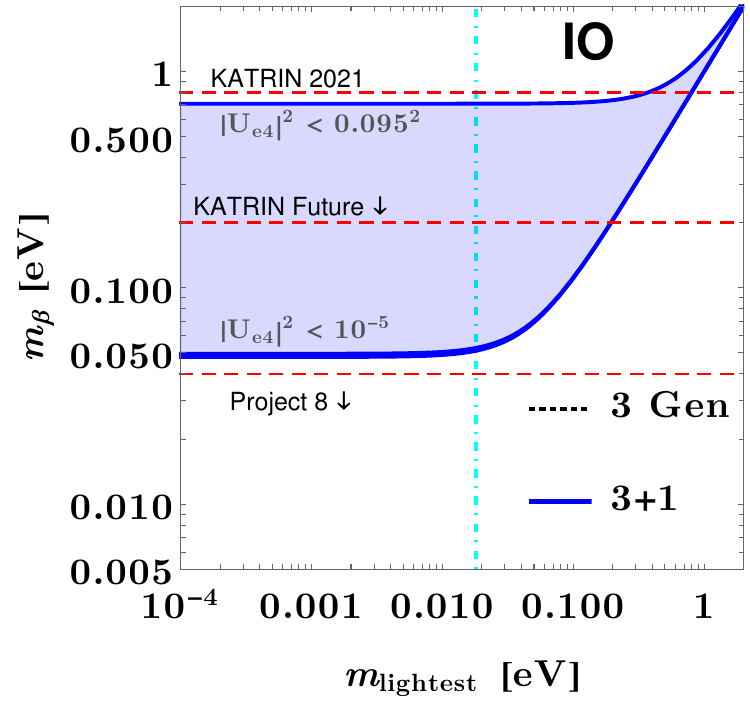}
    \caption{$m_{\beta}$ vs lightest neutrino mass for 3+1 scenario for $m_4=10$ eV  for both NO and IO.  In both plots the gray (blue) shaded region represents the three (3+1) generation prediction.}
    \label{fig:mb3p1}
\end{figure}

We take $10~\text{eV}$ as the lowest mass value for the additional neutrinos, following the $T$-matrix dataset in Eq. (\ref{eq:t_matrix}) from Ref.~\cite{Blennow:2025qgd} used in this work. 
The introduction of an eV-scale exotic neutrino strictly enhances the effective mass $m_\beta$, uniformly broadens the predicted kinematic bands for both the normal (left panel) and inverted (right panel) mass orderings with $m_4=10 $ eV as shown in Fig. \ref{fig:mb3p1}.  In both panels, the gray shaded region within the black dotted lines represents the allowed region for three standard neutrinos, whereas the blue continuous lines (with blue shaded region) denote the $3+1$ framework using the mixing bounds on $U_{e4}$ obtained in Section~\ref{sec:3p1}. The region to the right of the vertical dash-dotted cyan line is disallowed by the cosmological bound on the sum of neutrino masses, i.e., $\sum m_\nu < 0.12\text{ eV}$~\cite{Planck:2018vyg}\footnote{We note that in standard $\Lambda\text{CDM}$ cosmology, a $10\text{ eV}$ exotic neutrino with standard-exotic mixing in the upper range of our allowed interval would thermalize in the early universe via oscillations, violating cosmological bounds on the effective number of relativistic species ($N_{\text{eff}}$) and the total neutrino mass. Throughout our analysis, we therefore treat the cosmological limit on $\sum m_\nu$ as applying strictly to the standard neutrino sector, implicitly assuming a non-standard cosmological mechanism (such as secret sterile-neutrino self-interactions~\cite{Hannestad:2013ana, Dasgupta:2013zpn,Berryman:2022hds} or a low reheating temperature~\cite{Gelmini:2004ah,Barbieri:2025moq}), that suppresses sterile thermalization prior to decoupling.}. From top to bottom, the three horizontal red dashed lines indicate the current upper limit from KATRIN 2021~\cite{KATRIN:2021uub} alongside the future sensitivity projections of KATRIN~\cite{KATRIN:2021dfa} and Project~8~\cite{Project8:2022wqh}.  In addition, the intermediate blue continuous line corresponding to $\vert{}U_{e4}\vert{}^2 < 10^{-5}$ is included to illustrate a representative strong bound on additional neutrino states~\cite{Mirizzi:2013kva}. Therefore, it is clear that the obtained mixing bound from Section \ref{sec:3p1}, $\vert{}U_{e4}\vert{} \in [0.00002,0.095]$, significantly contributes to $m_{\beta}$, making it accessible to current and future experiments. In the left panel of Fig. \ref{fig:mb3p1}, for NO, we find three distinct lines for 3+1 predictions on $m_{\beta}$ for $|U_{e4}|^2 =0.095^2, 10^{-5}$ and $0.00002^2$ respectively. Whereas in the right panel, for IO, the predictions for $m_{\beta}$ almost coincide with predictions for the three-generation framework. The KATRIN 2021 limit already excludes the upper boundary of our matrix-derived mixing interval ($\vert{}U_{e4}\vert{}^2 <0.095^2$) for NO, while the future KATRIN and Project~8 programs will probe further into the remaining $3+1$ parameter space across both mass orderings, providing a direct kinematic complement to the neutrinoless double beta decay searches discussed below.

\subsection{Neutrinoless double beta decay}

The determination of precise interval bounds and correlations for the standard-exotic mixing matrix $U_{lh}$ allows us to directly evaluate the implications of non-unitary mixing for neutrinoless double beta decay ($0\nu\beta\beta$). If the additional neutral fermion states are of Majorana type, they contribute directly to the effective Majorana mass $m_{ee}^{\text{tot}}$ governing the decay rate $\Gamma_{0\nu\beta\beta} \propto G_{0\nu} |\mathcal{M}_{0\nu}^{\text{light}}|^2 |m_{\beta\beta}|^2$.
Taking into account both standard light neutrinos ($m_1, m_2, m_3$) and additional intermediate neutral states $N_k$ with masses $M_k$, the total effective Majorana mass parameter is given by\footnote{{The interpolating formula in Eq.  (\ref{eq:mee_general})  only loses precision in the transition region where $M_k \sim p_F \approx 10\text{–}500\text{ MeV}$, where full nuclear matrix element calculations, rather than a simple factorized $f(M_k, p_F)$, are required. For $M_k \gg 1$ GeV, the relation (in Eq. \ref{eq:mee_general}) is different \cite{Gluza:2002vs}. }}:
\begin{equation}
m_{\beta\beta} = \left| \sum_{i=1}^3 U_{ei}^2 m_i + \sum_{k=1}^{N_s} (U_{lh})_{e k}^2 M_k \, f(M_k, p_F) \right| ,
\label{eq:mee_general}
\end{equation}
where $f(M_k, p_F)$ is a nuclear structure factor accounting for the neutrino propagator in the nuclear medium, with $p_F \approx 100~\text{MeV}$ representing the characteristic Fermi momentum of nucleons. The interpolation function takes the form $f(M_k, p_F) \approx 1$ for light exotic states ($M_k \ll p_F$) and $f(M_k, p_F) \approx \frac{\mathcal{M}_{0\nu}^{\text{heavy}}}{\mathcal{M}_{0\nu}^{\text{light}}} \frac{\langle p_F^2 \rangle}{M_k^2}$ for heavy exotic states ($M_k \gg p_F$).

In the $3+1$ scenario, the standard-additional mixing block reduces to a single column $U_{lh} = (U_{e4}, U_{\mu 4}, U_{\tau 4})^T$. For 3+1 scheme (with light exotic neutrinos, $M_k \ll p_F$) the $m_{\beta\beta}$ can be written as

\begin{align}
m_{\beta\beta} = \left\vert{} \sum_{i=1}^{4} U_{ei}^2 m_i \right\vert{}
\end{align}
Here we have $|U_{e4}|$ in the range $0.00002$ and $0.095$. 
 \begin{figure}[h!]
    \centering
    \includegraphics[width=.45\linewidth]{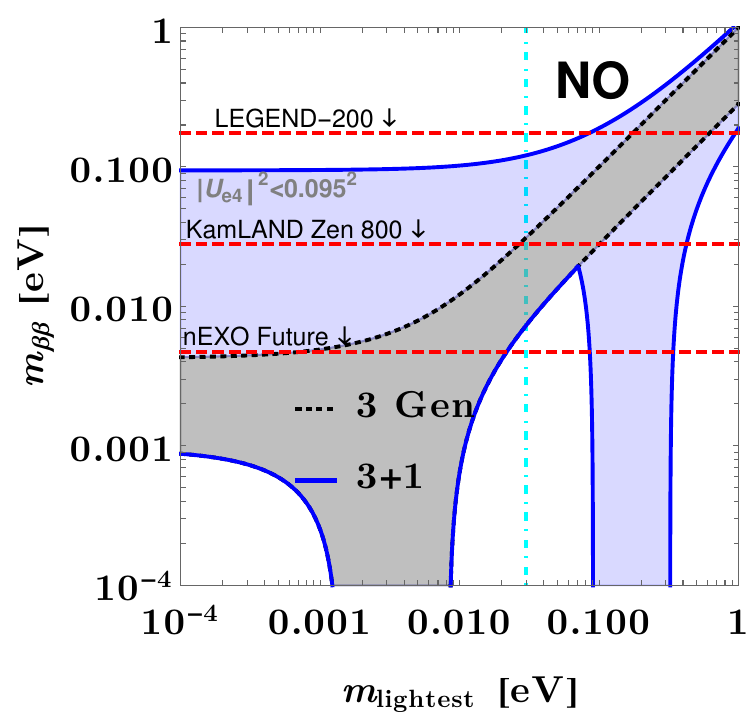}\qquad
    \includegraphics[width=.45\linewidth]{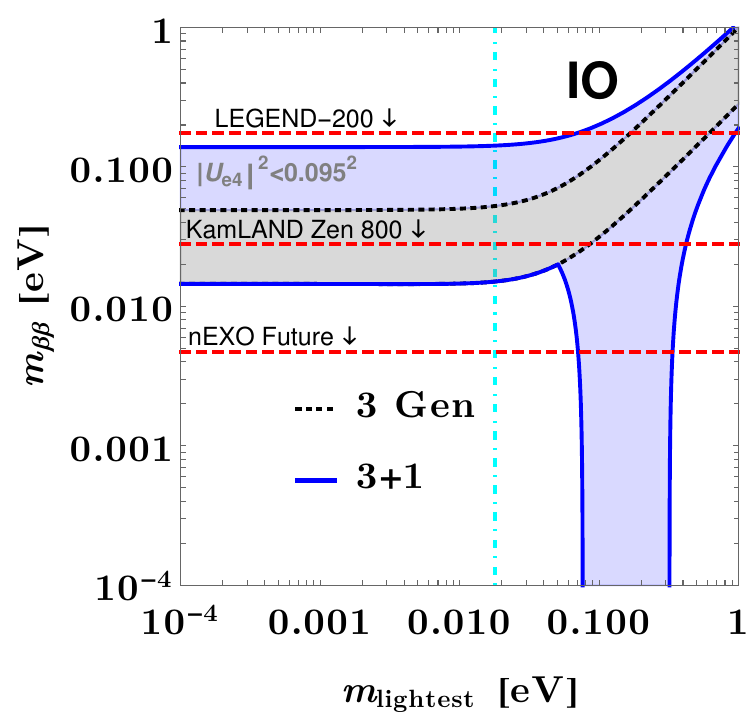}
    \caption{$m_{\beta\beta}$ against the lightest neutrino mass  for 3+1 scenario with $m_4=10$ eV for both NO (left panel) and IO (right panel). In both plots the gray (blue) shaded region represents the three (3+1) generation prediction.}
    \label{fig:mbb3p1}
\end{figure}
In Fig. \ref{fig:mbb3p1} we have considered the mass of the exotic neutrino $m_4$ to be 10 eV for both NO (left panel) and IO (right panel). In both of the panels, the black dotted lines represent the allowed region (shaded in gray) with 3 standard neutrinos, whereas the blue continuous lines represent the allowed region with 3+1 scenario (shaded in blue) with the $U_{e4}$ obtained in Section \ref{sec:3p1}. Here also, the region beyond the vertical dash-dotted cyan line is disallowed by the cosmology.  The three horizontal red dashed lines from the top to bottom indicate the most stringent upper limits on $m_{\beta\beta}$ (evaluated using the most optimistic nuclear matrix elements) from the combined LEGEND-200, GERDA, and MAJORANA DEMONSTRATOR analysis~\cite{LEGEND:2025jwu} and KamLAND-Zen 800~\cite{KamLAND-Zen:2024eml}, alongside the projected sensitivity of nEXO~\cite{nEXO:2021ujk} in both panels. These  $0\nu\beta\beta$ programs provide a decisive probe of the additional mixing parameter space. Existing limits from LEGEND-200 and KamLAND-Zen 800 already constrain the upper boundary of our matrix-derived mixing interval ($\vert{}U_{e4}\vert{}^2 <0.095^2$), while future nEXO will  probe the remaining $3+1$ parameter space for both mass orderings. For NO, the additional mixing term $\vert{}U_{e4}\vert{}^2 m_4$ generates a second cancellation funnel at larger $m_{\text{lightest}}$ (distinct from the standard three-generation funnel) where the standard amplitude destructively interferes with the additional state via an opposing Majorana phase, given in the left panel of Fig. \ref{fig:mbb3p1}. 
Now, for 3 generations IO, there exists a larger lower bound on $m_{\beta\beta}$ given by the black dotted lines in the right panel of Fig. \ref{fig:mbb3p1}. Interestingly, the $3+1$ framework introduces an expected deep cancellation funnel in the IO regime as well, considering $m_4=10$ eV.
However, once the standard cosmological bound on the sum of standard neutrino masses is imposed~\cite{Planck:2018vyg}, both the second NO cancellation region and this IO cancellation funnel are already excluded, restoring a robust lower target for nEXO in the IO scenario.

\section{Constraints on the four-generation quark mixing matrix from singular values}\label{sec:quark}
The CKM mixing matrix in the quark sector
\begin{align}
V_{\texttt{CKM}}  =
\left(
\begin{array}{ccc}
V_{ud} & V_{us} & V_{ub} \\
V_{cd} & V_{cs} & V_{cb} \\
V_{td} & V_{ts} & V_{tb}
\end{array}
\right)  
\end{align}
closely parallels the PMNS matrix in the neutrino sector and can be parameterized in the exact same way, up to additional Majorana phases if neutrinos are Majorana fermions,
\begin{small}
\begin{align}
\label{ckm_para}
V_{\texttt{CKM}} =
\left(
\begin{array}{ccc}
1 & 0 & 0 \\
0 & c_{23}  & s_{23} \\
0 & -s_{23} & c_{23}
\end{array}
\right)
\left(
\begin{array}{ccc}
c_{13} & 0 & s_{13} e^{-i\delta} \\
0 & 1 & 0 \\
-s_{13} e^{i\delta} & 0 & c_{13}
\end{array}
\right)
\left(
\begin{array}{ccc}
c_{12} & s_{12} & 0 \\
-s_{12} & c_{12} & 0 \\
0 & 0 & 1
\end{array}
\right).
\end{align}
\end{small}
The primary distinction between the two matrices lies in the numerical values of their mixing parameters and, consequently, in their overall structure. In the quark sector, the current $1\sigma$ bounds on the mixing parameters are (Sec.~12 \cite{PDGsection12} of Ref.~\cite{ParticleDataGroup:2026mpi})
\begin{align}
\label{ckm_limits}
\begin{split}
&\sin\theta_{12} = 0.22517 \pm 0.00068 , \quad \sin\theta_{23} = 0.04189^{+0.00081}_{-0.00069} , \\
&\sin\theta_{13} = 0.003763^{+0.000088}_{-0.000083} , \quad \quad  \ \
\delta = 1.154 \pm 0.025.
\end{split}    
\end{align}
These parameters exhibit the following hierarchy $s_{13} \ll s_{23} \ll s_{12} \ll1$ which translates into the allowed ranges of the mixing elements
\begin{align}\label{eq:ckm_int}
\vert V_{\texttt{CKM}} \vert =
\left(
\begin{array}{ccc}
\left[ 0.97415, 0.97447 \right] & \left[ 0.22449, 0.22585 \right] & \left[ 0.00368, 0.003851 \right] \\
\left[ 0.22435, 0.22571 \right] & \left[ 0.97329, 0.97361 \right] & \left[ 0.0412, 0.0427 \right] \\
\left[ 0.00846, 0.00882 \right] & \left[ 0.04049, 0.04196 \right] & \left[ 0.999081, 0.999144 \right]
\end{array}
\right),    
\end{align}
or written in an explicit interval form (complex elements taken into account)
\begin{align}
\begin{split}
&V_{ud} \in \left[ 0.97415, 0.97447 \right], \\
&V_{us} \in \left[ 0.22449, 0.22585 \right], \\
&V_{ub} \in \left[ 0.00141, 0.00165 \right] - i \left[ 0.00356, 0.00333 \right] , \\
&V_{cd} \in \left[ -0.22572, -0.22434\right] - i \left[ 0.000148, 0.000134 \right], \\
&V_{cs} \in \left[ 0.97326, 0.97364 \right] - i \left[ 0.000034, 0.000031 \right], \\
&V_{cb} \in \left[ 0.0412, 0.0427 \right], \\
&V_{td} \in \left[ 0.00765, 0.00828\right] - i\left[ 0.00347, 0.00324 \right], \\
&V_{ts} \in \left[ -0.04198, -0.04045 \right] - i\left[ 0.000803, 0.000746 \right], \\
&V_{tb} \in \left[ 0.999081, 0.999144 \right].
\end{split}  
\label{ckm_int}
\end{align}
Unlike in the neutrino sector, where direct parameterizations of unitarity violation such as the $\alpha$ or $\eta$ formalisms are readily available, no dedicated experimental dataset directly parameterizes deviations from unitarity in the CKM matrix. Consequently, in our analysis of standard–exotic quark mixing, we must rely on the global unitarity fits cited above. At first glance, using unitarity-constrained fits to probe non-unitarity might appear contradictory; however, each bound in Eq.~\eqref{eq:ckm_int} carries finite experimental uncertainties. When these limits are treated as independent allowed intervals, without imposing the unitarity correlations among matrix elements, the resulting region encloses a broad family of non-unitary matrices. This perspective is rigorously justified within our singular-value framework: as follows from Eqs.~\eqref{eq:unitary}--\eqref{eq:3_3} and the underlying matrix geometry \cite{Bielas:2017lok,Flieger:2022ekj}, all physically admissible mixing matrices (contractions) reside within the convex hull of the unitary matrices. In other words, unitary matrices are the extreme points of the admissible set, whereas physically relevant non-unitary mixing matrices lie strictly inside these unitarity bounds.

Repeating the procedure described for neutrinos, the calculated maximal and minimal singular values allowed for the interval quark mixing matrix  in Eq. \eqref{ckm_int} are
\begin{align}\label{eq:sing_val_ckm}
\begin{split}
&\sigma_{1} \in [0.99994, 1.00116], \\
&\sigma_{2} \in [0.9996, 1.0004], \\
&\sigma_{3} \in [0.99882, 1.00006].
\end{split}
\end{align}
The resulting allowed ranges for the singular values of the CKM matrix are considerably narrower than those obtained for neutrinos in Eq.~\eqref{eq:neutrino_sv_lower_bound}, indicating that the CKM matrix is constrained to be much closer to unitarity than the PMNS matrix. Nevertheless, small deviations from unitarity remain experimentally viable. In what follows, we explore the phenomenological impact of mixing between the known quarks and a single additional exotic state.

\subsection{Bounds for mixing with additional quark family}
Following the same procedure used for neutrinos, we can estimate bounds on mixing with an additional quark state. The key difference is that, for quarks, experimental data are not available in a triangular parameterization analogous to the $\alpha$ representation in Eq.~\eqref{eq:alpha_para}; consequently, we apply the Sing–Thompson theorem rather than the Weyl–Horn theorem. In the quark sector, we scan the third singular value $\sigma_{3}$ starting from its lower bound of $0.99882$ in Eq.~\eqref{eq:sing_val_ckm} in increments of $10^{-5}$, while fixing the first and second singular values exactly as in the $3+1$ neutrino scenario ($\sigma_{1} = \sigma_{2} = 1 \pm 3 \times 10^{-5}$). This scan yields $708$ independent sets of singular values. Just as in the neutrino analysis, the bounds in Eq.~\eqref{eq:sing_val_ckm} were derived without assuming a specific number of extra states; out of the $708$ candidate sets, $284$ admit $3 \times 3$ matrices compatible with the experimental intervals in Eq.~\eqref{ckm_limits}. From these admissible sets, we find that the minimal allowed value of the third singular value in the presence of one additional exotic quark is
\begin{equation}
\sigma_{3} = 0.99947 ,.\label{qsigma3}
\end{equation}
Applying the CS decomposition, we then obtain the corresponding $1\sigma$ bounds on standard–exotic quark mixing
\begin{align}
\vert {V_{q q'}} \vert \leq 
\left(
\begin{array}{c}
 0.025 \\
 0.026 \\
 0.013
\end{array}
\right) \,. \label{eq:qurkabs}
\end{align}

In \cite{Alok:2010zj}, a global fit for exotic quark masses of $400\,\text{GeV}$ and $600\,\text{GeV}$ constrains the matrix elements governing mixing between the standard and fourth-generation quarks to $\vert \tilde{V}_{uq'} \vert < 0.06$, $\vert \tilde{V}_{cq'} \vert < 0.027$, and $\vert \tilde{V}_{tq'} \vert < 0.31$ at $3\sigma$.  Our model-agnostic result in Eq.~\eqref{eq:qurkabs} yields $\vert V_{uq'} \vert < 0.05$, $\vert V_{cq'} \vert < 0.052$, and $\vert V_{tq'} \vert < 0.026$ at $3\sigma$. Earlier bounds on chiral fourth-generation matter were also derived in \cite{Kribs:2007nz}, giving $\vert{}V_{u q'}\vert{} \lesssim 0.04$ and $\vert{}V_{c q'}\vert{} \lesssim 0.17$ at $1\sigma$. Notably, the limits in both \cite{Kribs:2007nz} and \cite{Alok:2010zj} rely on specific flavor-changing and electroweak precision observables (including LEP Electroweak Working Group data) and depend explicitly on the heavy quark masses, whereas our bounds follow purely from the unitarity structure of the extended mixing matrix.

Having obtained the upper bounds on the magnitudes of the mixing elements in Eq.~\eqref{eq:qurkabs}, we now extract the exact values corresponding to each individual limit
\begin{align}
V_{u q'}: \;\;\;& \begin{pmatrix}{\bf 0.02470} \\ 0.01710 + 0.000082 i \\ -0.00755+0.000138 i \end{pmatrix}, \\
V_{c q'}: \;\;\;& \begin{pmatrix} 0.00996 \\ {\bf -0.02580 + 0.000056 i} \\ -0.00733 + 0.00108 i \end{pmatrix}, \\
V_{t q'}: \;\;\;& \begin{pmatrix} 0.00969 \\ 0.01688 - 0.00028 i \\ {\bf -0.01264 + 0.00107 i} \end{pmatrix}.
\end{align}

\begin{figure}[h!]
    \centering
    \includegraphics[width=.318\linewidth]{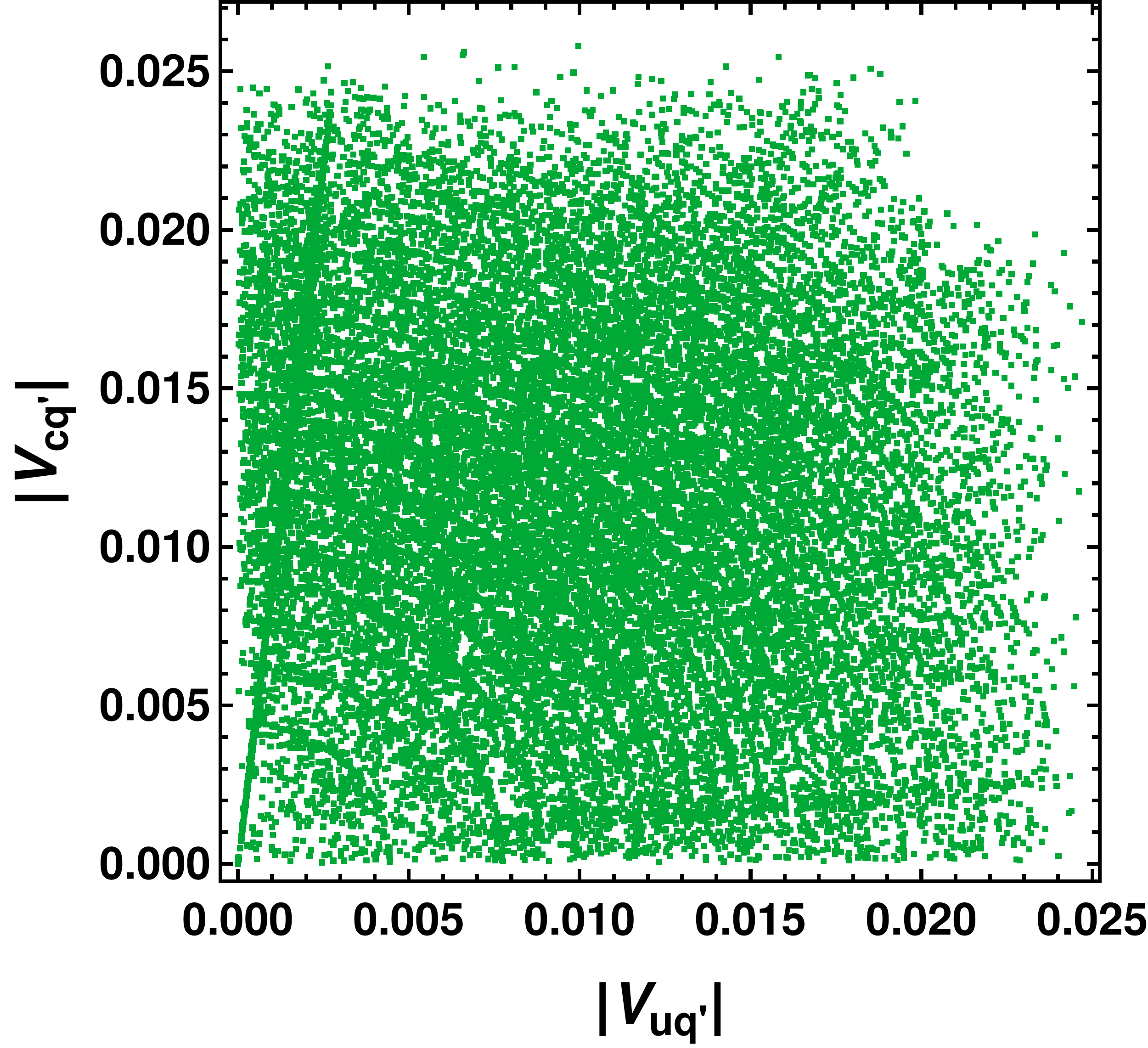}
\includegraphics[width=.318\linewidth]{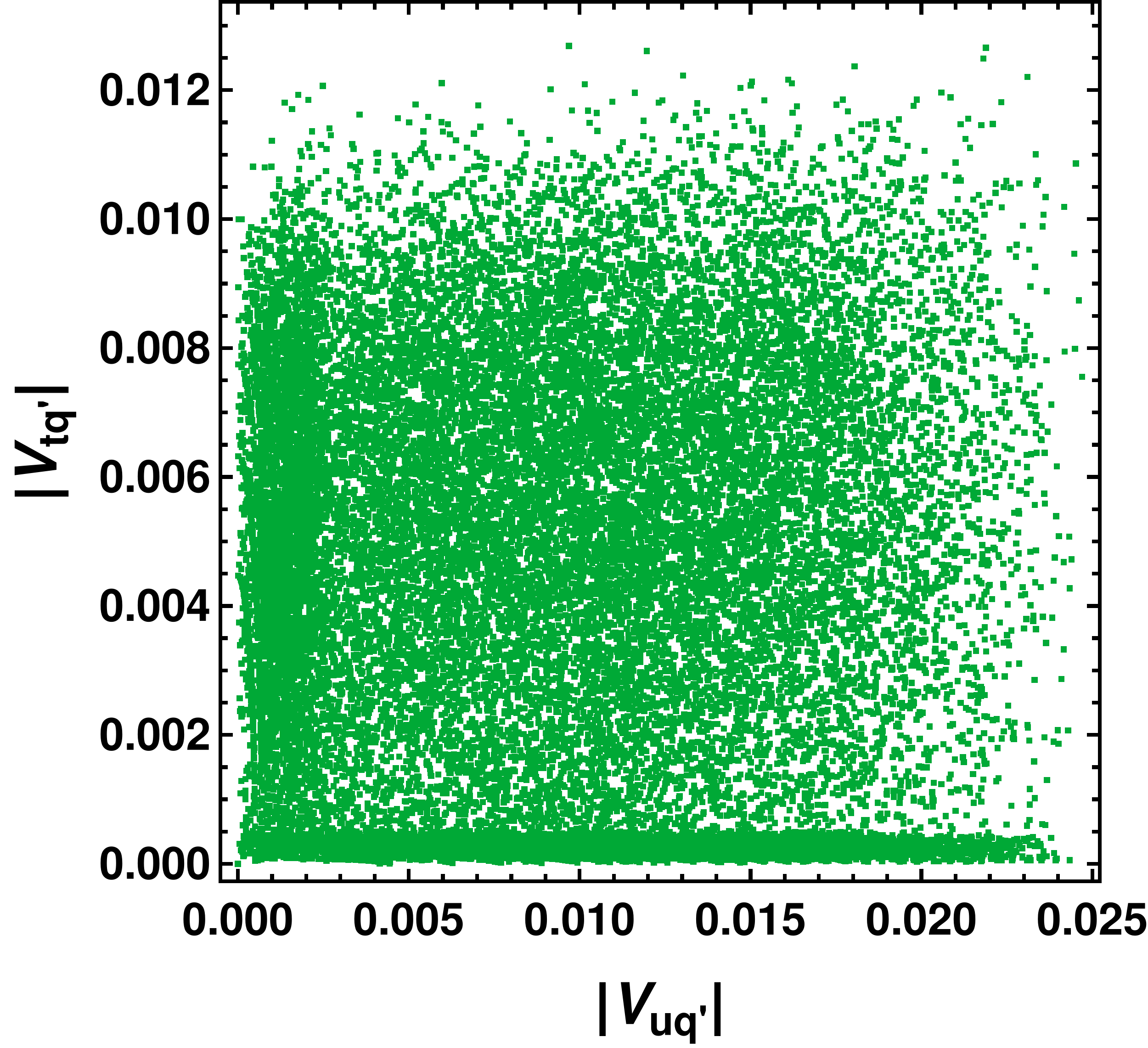}  \includegraphics[width=.31\linewidth]{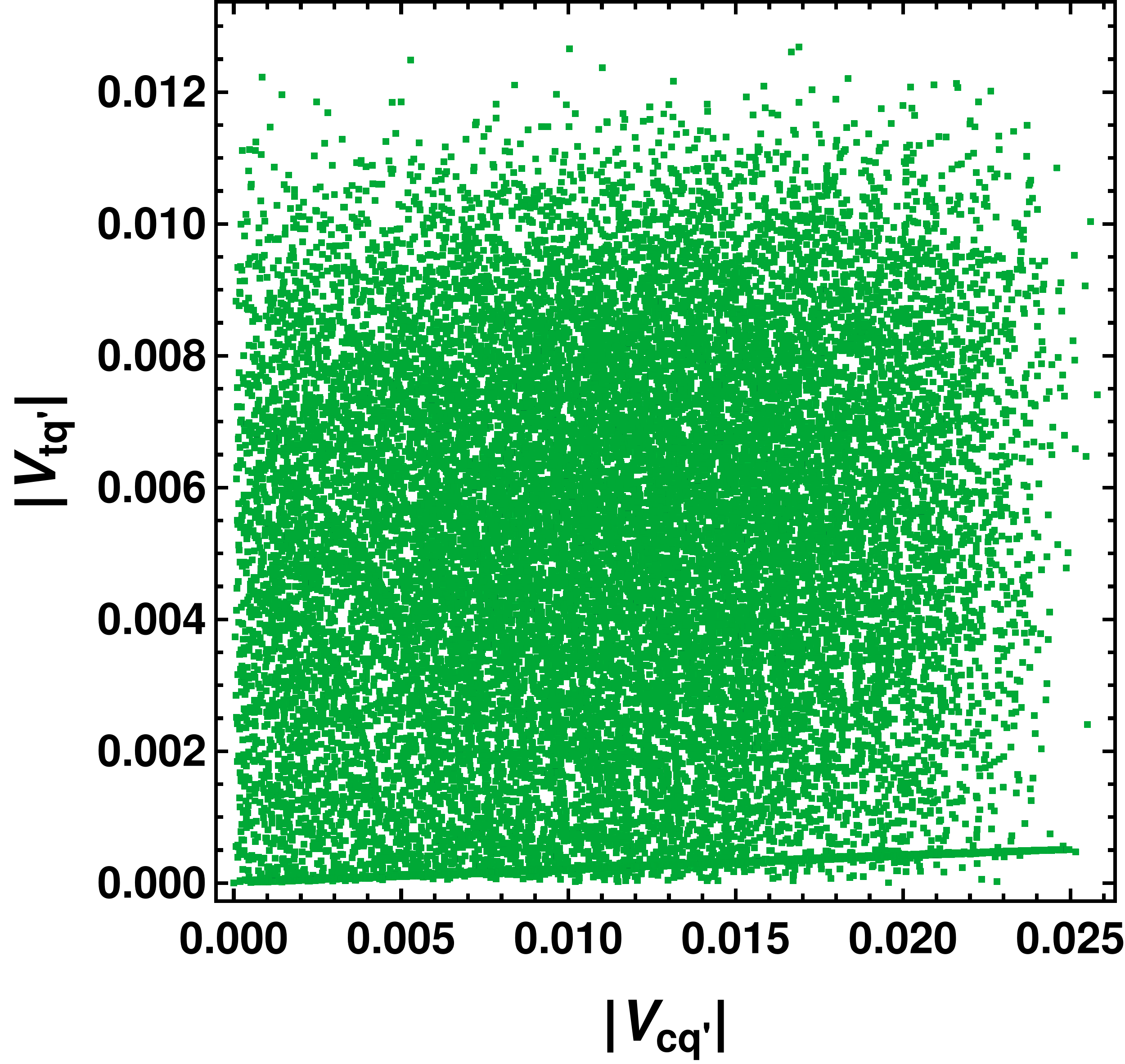}
    \caption{Correlations among the quark mixing matrix elements $\vert{}V_{qq'}\vert{}$ in the $3+1$ scenario.}
    \label{fig:q3p1}
\end{figure}

\begin{figure}[h!]
    \centering
    \includegraphics[width=.31\linewidth]{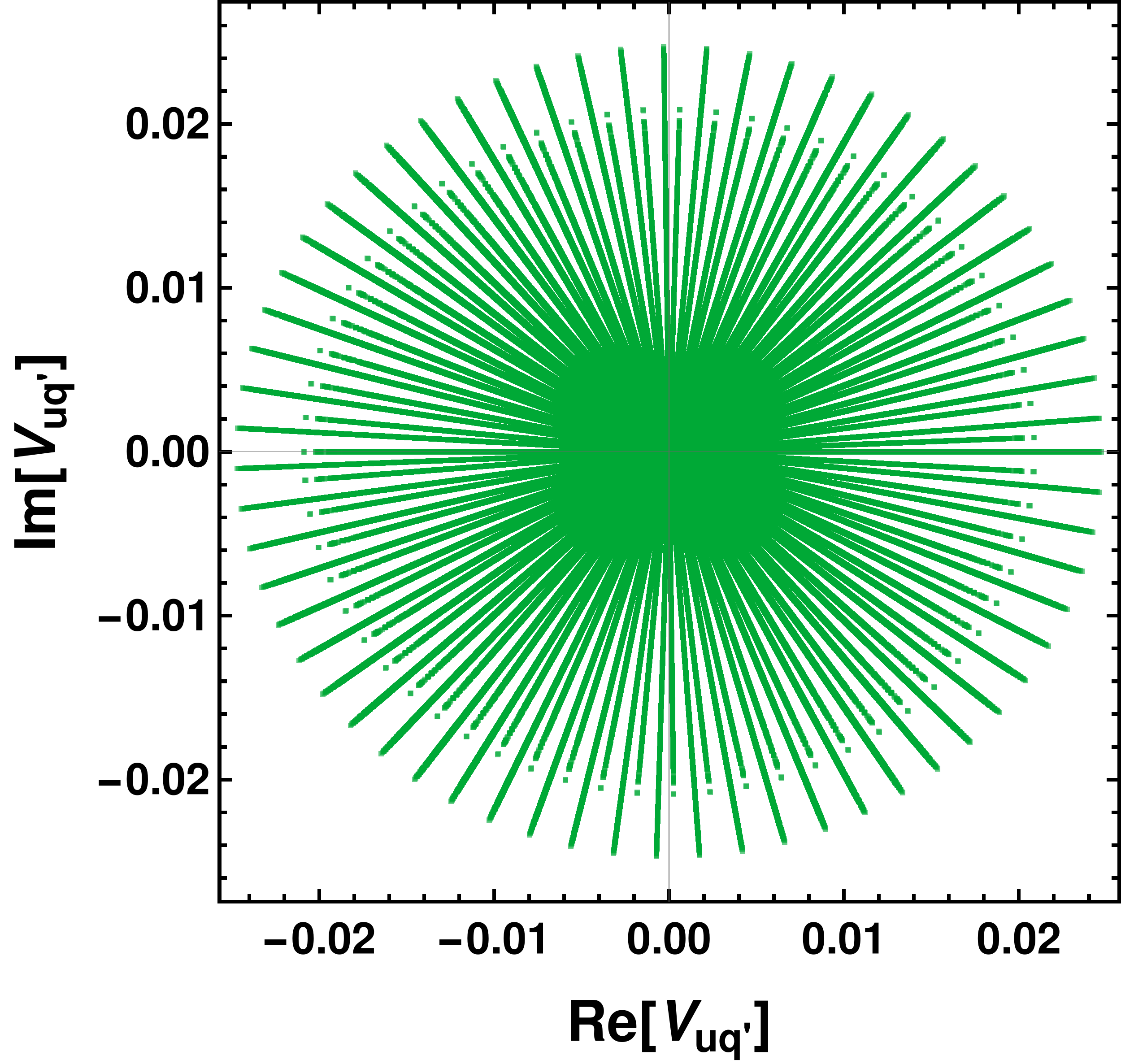}
     \includegraphics[width=.31\linewidth]{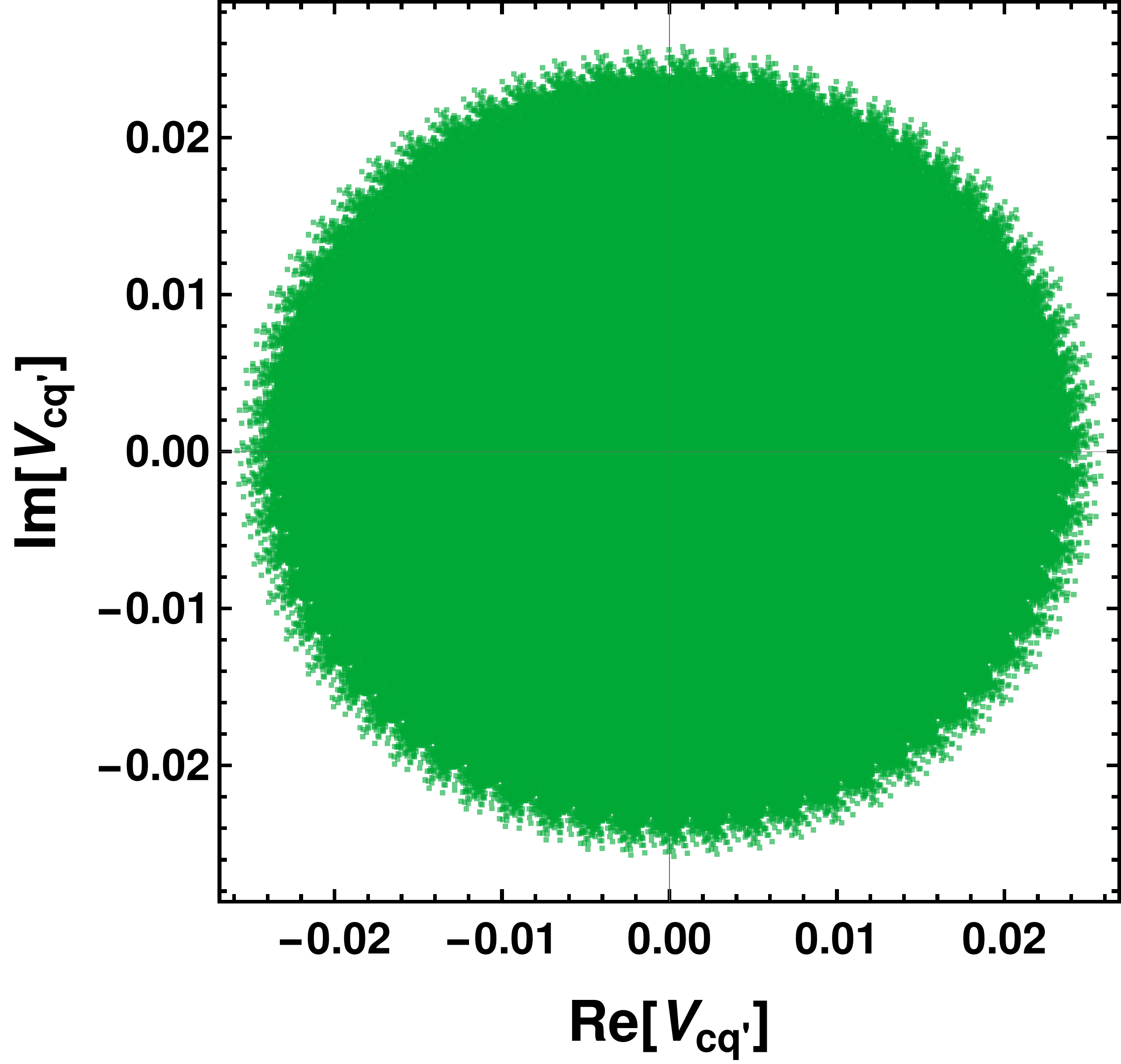}
      \includegraphics[width=.31\linewidth]{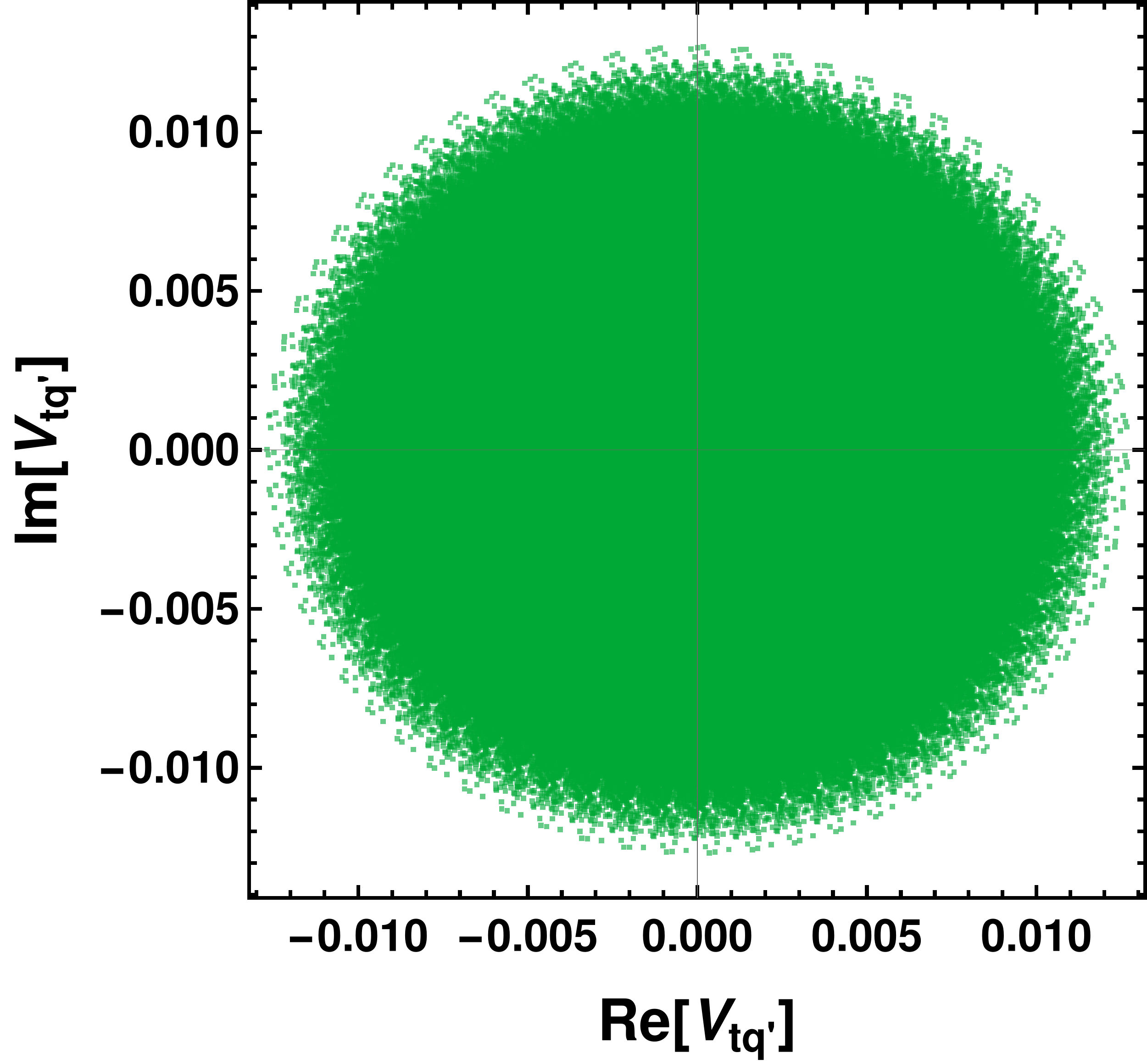}
    \caption{Correlations among the real and imaginary parts of $V_{qq'}$ in the $3+1$ quark scenario.}
    \label{fig:ReImQ}
\end{figure}

\begin{figure}[h!]
    \centering
    \includegraphics[width=.31\linewidth]{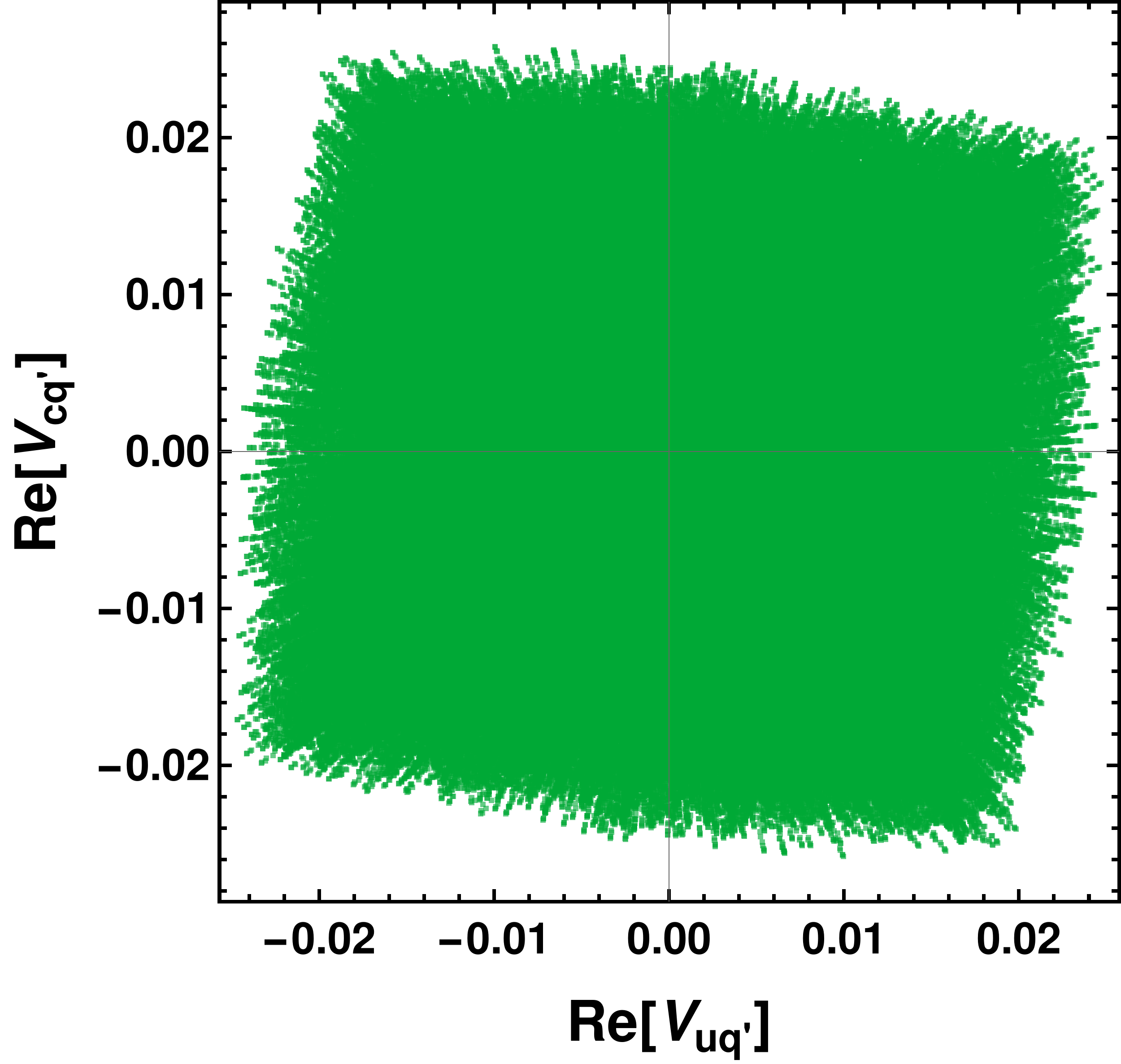}
     \includegraphics[width=.31\linewidth]{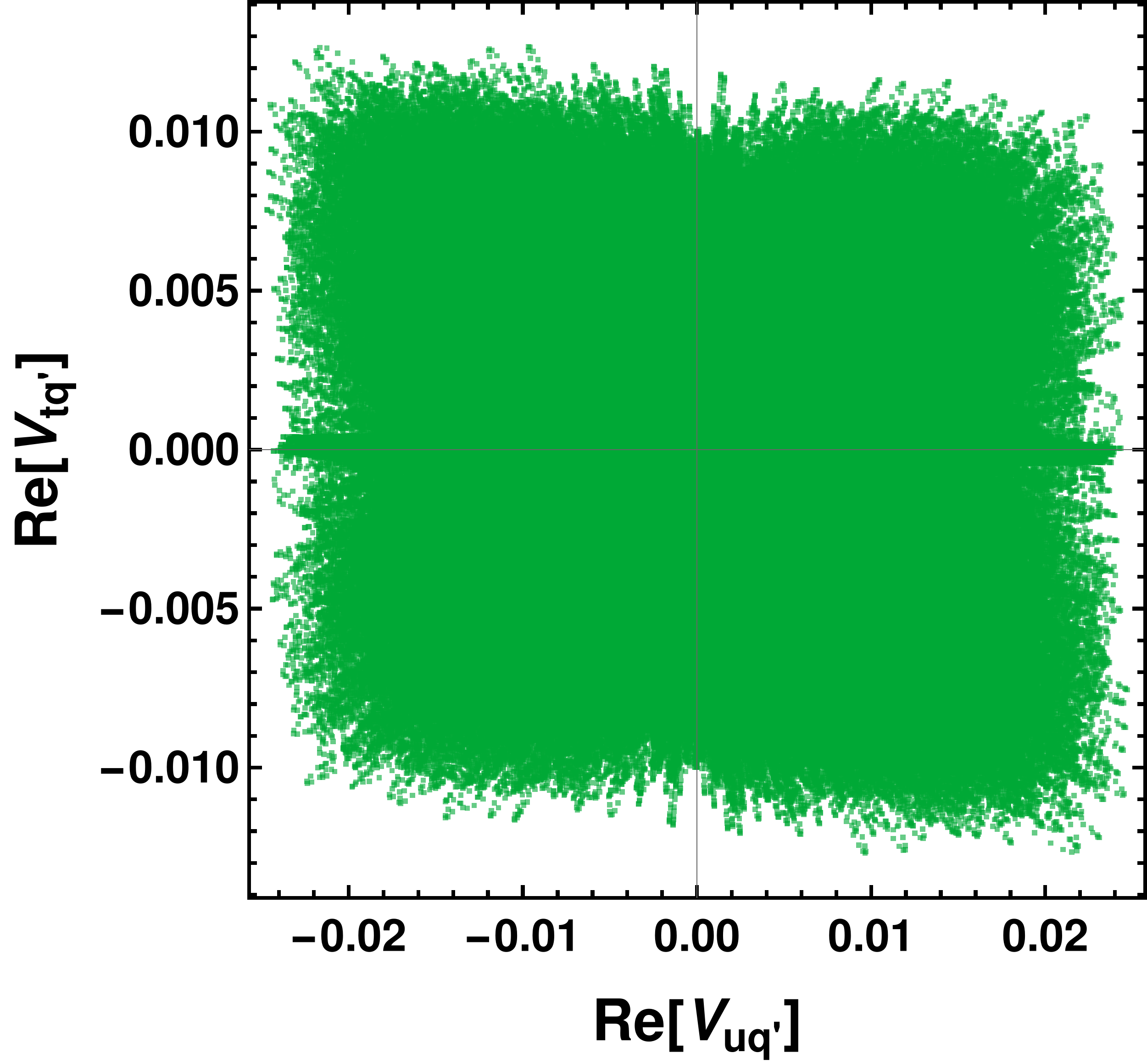}
      \includegraphics[width=.31\linewidth]{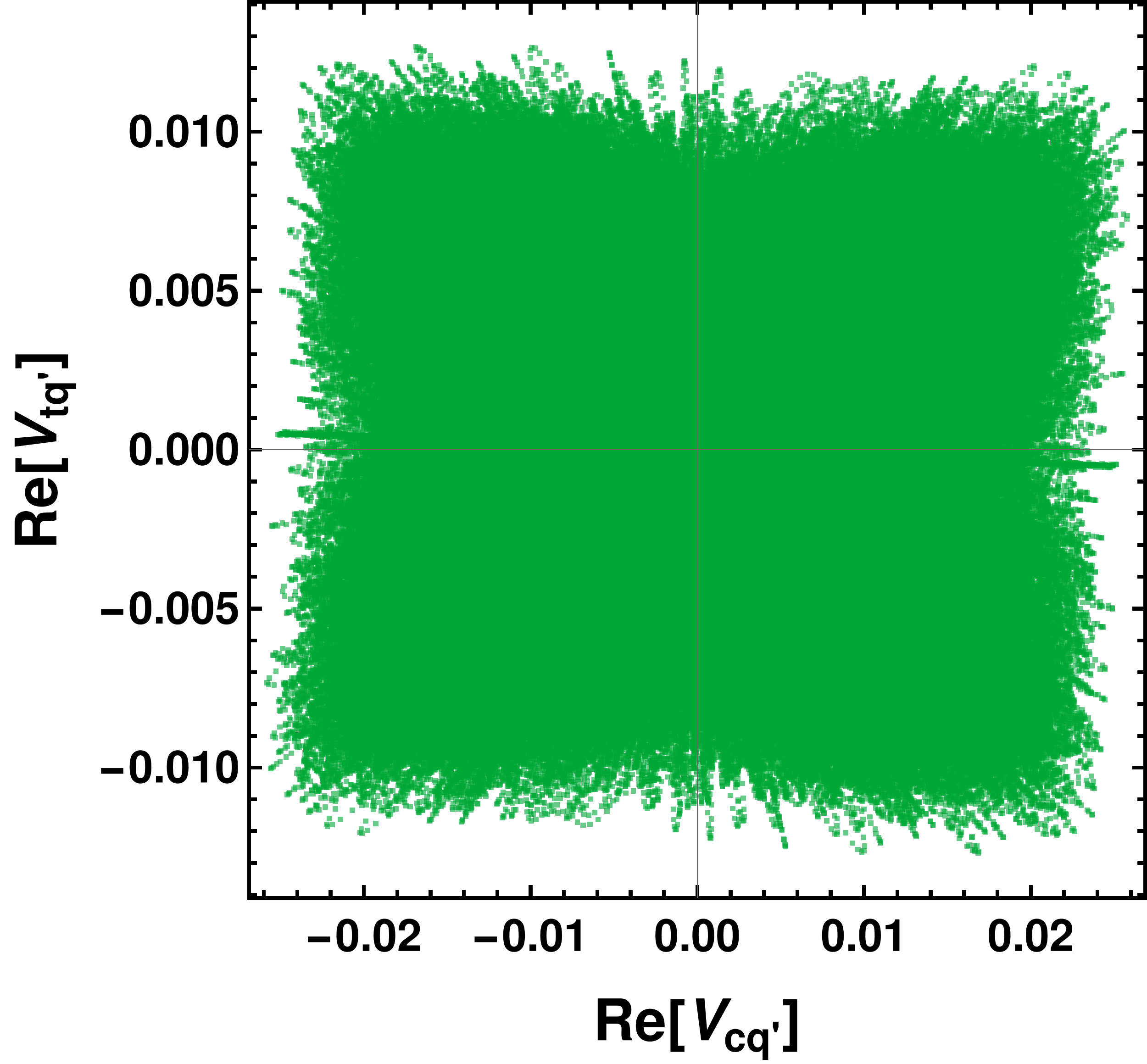}
    \caption{Correlations among the real parts of $V_{qq'}$ in the $3+1$ quark scenario.}
    \label{fig:ReReQ}
\end{figure}

\begin{figure}[h!]
    \centering
    \includegraphics[width=.31\linewidth]{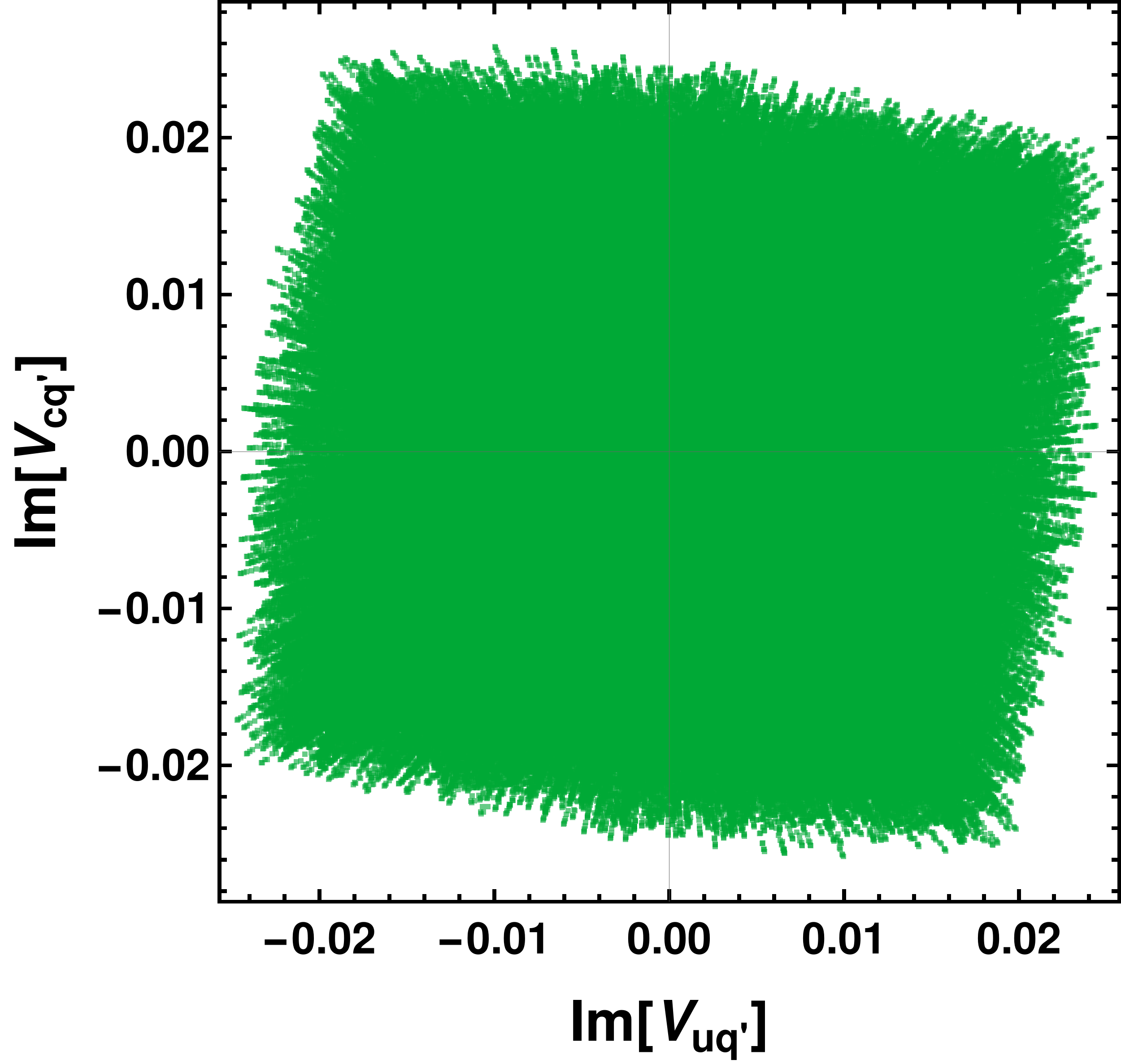}
     \includegraphics[width=.31\linewidth]{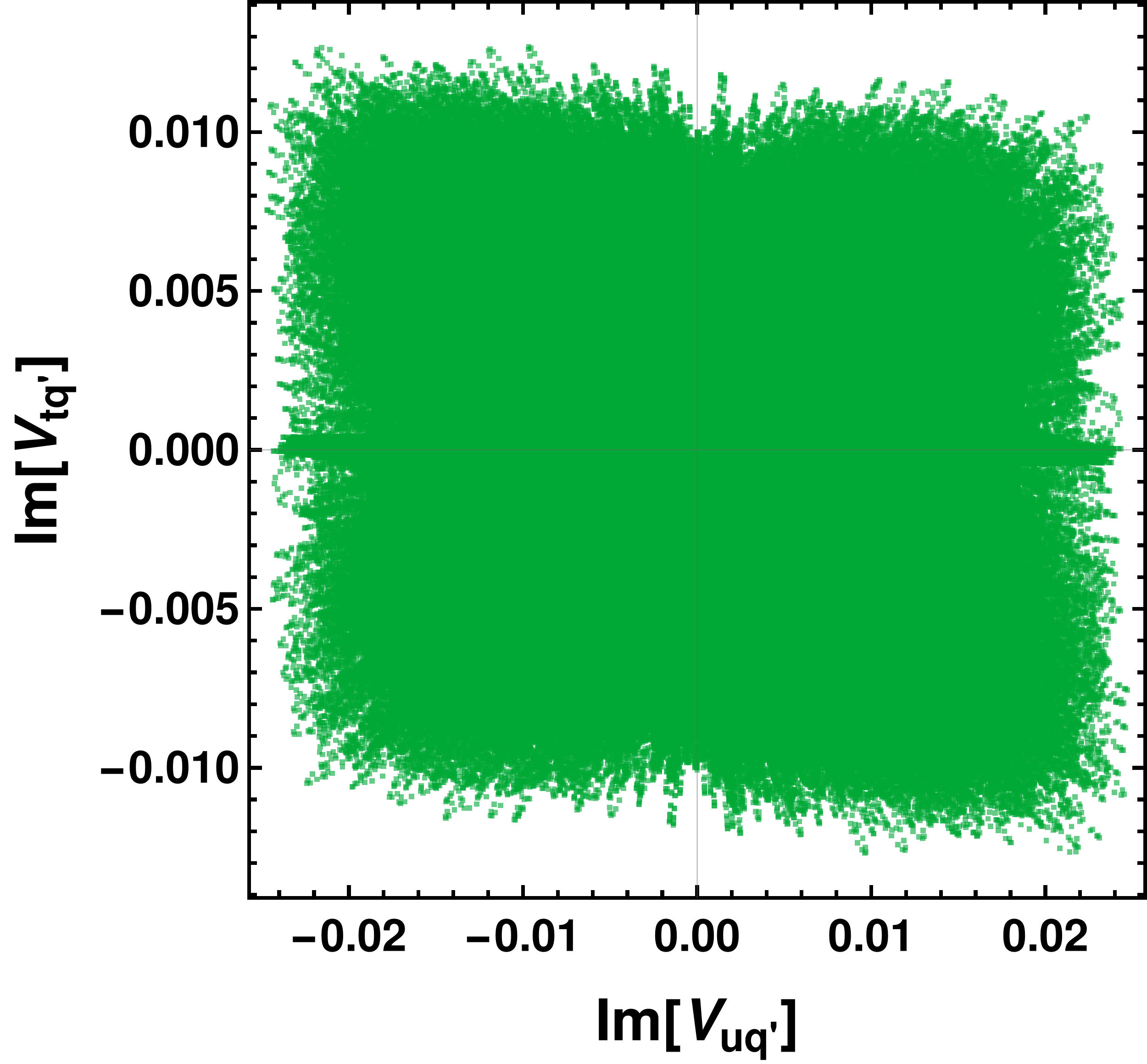}
      \includegraphics[width=.31\linewidth]{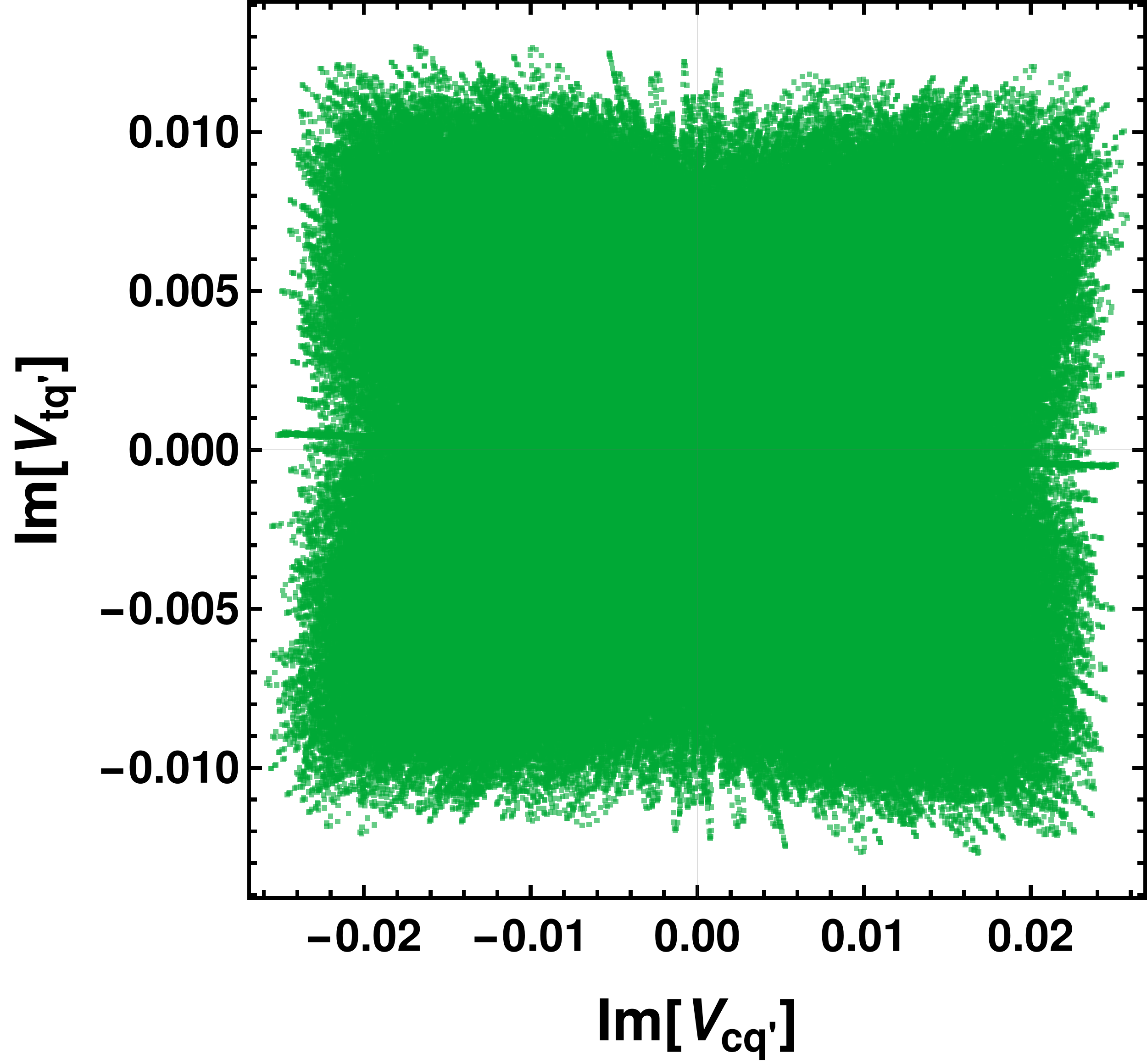}
    \caption{Correlations among the imaginary parts of $V_{qq'}$ in the $3+1$ quark scenario.}
    \label{fig:ImImQ}
\end{figure}

Because the CKM intervals in Eq.~\eqref{ckm_int} accommodate CP violation, the reconstructed standard–exotic mixing entries $V_{qq'}$ are complex, with their $3+1$ correlations illustrated in Figs.~\ref{fig:q3p1}--\ref{fig:ImImQ}. First, the correlations among the magnitudes $\vert{}V_{qq'}\vert{}$ are shown in the $\vert{}V_{uq'}\vert{}$--$\vert{}V_{cq'}\vert{}$, $\vert{}V_{uq'}\vert{}$--$\vert{}V_{tq'}\vert{}$, and $\vert{}V_{cq'}\vert{}$--$\vert{}V_{tq'}\vert{}$ planes in Fig.~\ref{fig:q3p1}. Next, Fig.~\ref{fig:ReImQ} maps each entry in the complex plane ($\mathrm{Re}[V_{qq'}]$ vs.\ $\mathrm{Im}[V_{qq'}]$) within the upper bounds established in Eq.~\eqref{eq:qurkabs}, while Figs.~\ref{fig:ReReQ} and \ref{fig:ImImQ} display the pairwise correlations between their real and imaginary parts, respectively. Unlike the pronounced correlation patterns observed in the neutrino sector (Figs.~\ref{fig:3p1}--\ref{fig:3p2}), these inter-flavor quark correlations remain mild, being governed primarily by $4\times 4$ unitarity and the tight singular-value bound in Eq.~\eqref{qsigma3}.

\section{Conclusions and Outlook}
Our analysis is grounded in current experimental data from both the neutrino and quark sectors. In the neutrino sector, mixing parameters are extracted from global oscillation fits and encoded in the unitary PMNS matrix; incorporating additional exotic neutrino states induces non-unitarity in the $3 \times 3$ standard submatrix, requiring an extended parameterization. Specifically, we adopt global-fit constraints expressed as the product of the lower-triangular matrix $T$ in Eq.~\eqref{eq:t_matrix} and a unitary matrix.

In the quark sector, while the Particle Data Group reports individual measurements of the nine CKM magnitudes $\vert V_{ij} \vert$ together with row- and column-unitarity sum tests, no global fit or full correlation matrix is available that directly parametrizes deviations from CKM unitarity, analogous to the $\alpha$- or $\eta$-parametrizations ~\cite{Blennow:2025qgd} used in the lepton sector and discussed in Section \ref{sec:neutrino}. 
Instead, we directly use the $1\sigma$ PDG bounds on the CKM matrix.
Even without dedicated exotic-sector fits, analyzing the $3\times 3$ CKM matrix at the $1\sigma$ level, as discussed in Section \ref{sec:quark}, allows us to probe traces of non-unitarity and constrain potential standard–exotic mixing. While the observed $3\times 3$ mixing submatrices for known neutrinos and quarks may exhibit non-unitarity, the complete mixing matrix in any consistent underlying theory must be unitary regardless of its total dimension. Using tools from matrix theory, we reconstruct these higher-dimensional unitary matrices, thereby directly extracting constraints on the mixing between standard and exotic states. 

For neutrinos, we focus on the CP-conserving scenario (assuming real mixing matrices with no complex phases) and investigate extensions with one ($3+1$) and two ($3+2$) additional exotic states at an intermediate mass scale of $m \geq 10$\;eV, which is one of the three mass regimes discussed in \cite{Flieger:2019eor}. Because experimental constraints in the quark sector are significantly more restrictive, we limit our quark analysis to the case of a single additional state. Applying the Sing–Thompson and Weyl–Horn theorems alongside the CS decomposition, we identify the physical $3\times 3$ submatrices that can be embedded into higher-dimensional unitary matrices. Within these full unitary matrices we focus specifically on the top-right block governing standard–exotic mixing. Our approach determines the individual mixing elements between known neutrinos or quarks and the additional states without relying on perturbative approximations. In the $3+1$ neutrino scenario, using the same triangular-matrix input data as previous literature analyses, our exact method yields a broader region of allowed solutions and correspondingly looser upper bounds. In the $3+2$ scenario, these upper bounds on standard–exotic mixing become even less restrictive. Finally, we find strong correlations among the individual standard–exotic mixing elements in both the $3+1$ and $3+2$ frameworks.

Further, we study derived mixing bounds into direct mass observables for  $3+1$ scenario with a benchmark exotic state of $m_4 = 10\text{ eV}$. For tritium beta decay, we find that KATRIN already excludes the upper boundary of the allowed $\vert{}U_{e4}\vert{}$ interval in the NO, whereas the IO $m_\beta$ prediction remains below but very close to the existing KATRIN 2021 bound.  On the other hand, for neutrinoless double beta decay, the current LEGEND-200 and KamLAND-Zen 800 constrain the upper $m_{\beta\beta}$ region. Although the exotic state introduces a second cancellation funnel in the NO and a new deep cancellation funnel in the IO for $m_{\beta\beta}$, imposing the cosmological bound on the sum of standard neutrino masses excludes both regions, restoring a robust lower target for nEXO in the IO. Together, upcoming tritium beta-decay (KATRIN, Project 8) and $0\nu\beta\beta$ (nEXO) programs will provide a decisive, complementary probe of the remaining non-unitary $3+1$ parameter space.

In the quark sector, we obtain comparable or more stringent bounds on standard–exotic mixing than those previously reported in the literature, where constraints are typically derived for specific mass ranges of the exotic quark. In particular, we obtain an especially strong bound on the mixing between the top quark and the new state. In contrast to the neutrino sector, we do not observe strong correlations among the mixing elements in the exotic block of the quark mixing matrix.

For the quark community to study non-unitarity effects it would be beneficial to provide an analogous $\alpha$ representation in this sector.

Ultimately, one would like to connect fermion masses and mixing directly. For neutrino oscillations in matter, an eigenvector–eigenvalue identity has been utilized to relate mixing parameters to eigenvalues \cite{Denton:2019pka}
\begin{equation}
|v_{i,j}|^2\prod_{k=1;k\neq i}^{n}\left(\lambda_i(A)-\lambda_k(A)\right)=\prod_{k=1}^{n-1}\left(\lambda_i(A)-\lambda_k(M_j)\right),
\end{equation}
while \cite{Flieger:2020lbg} employed angles between subspaces to reconstruct neutrino mass matrices in the CP-invariant seesaw framework. Generalizing these techniques to singular values would allow them to cover arbitrary mass matrices. Alternatively, one could follow the methodology of the present work by applying the inverse singular value problem directly to construct mass matrices before analyzing their diagonalization; a combination of both approaches may ultimately be the most effective.

 \section*{Acknowledgements}

This work has been supported in part by the Polish National Science Center (NCN) under grant 2020/37/B/ ST2/02371, the Research Excellence Initiative of the University of
Silesia in Katowice and the Swiss National Science Foundation (SNSF) under grant MAPS IZ11Z0 230193.

\section*{Disclaimer} No artificial intelligence (AI) tools were used in the computations, data analysis, or derivation of results presented in this work.

\bibliographystyle{elsarticle-num-ID}
\bibliography{refs}

\end{document}